\documentclass[10pt,twocolumn,fleqn]{article}
\usepackage[a4paper,
  left=1.8cm, right=1.8cm,
  top=1.8cm, bottom=1.8cm,
  columnsep=0.6cm]{geometry}
\usepackage{graphicx}
\usepackage{hyperref}
\usepackage{amsmath}
\usepackage{amssymb}
\usepackage{lineno}
\usepackage{stfloats}
\usepackage{cite}

\usepackage{titlesec}
\titleformat{\section}{\large\bfseries}{\thesection}{0.8em}{}
\titleformat{\subsection}{\normalsize\bfseries}{\thesubsection}{0.8em}{}
\titleformat{\subsubsection}{\normalsize\itshape}{\thesubsubsection}{0.8em}{}
\makeatletter

\renewcommand{\and}{\unskip,\ \ignorespaces}  
\makeatother
\newenvironment{acknowledgements}{\section*{Acknowledgements}}{}

\begin{document}

\title{Constraining cold-nuclear-matter effects on low-mass Drell-Yan dileptons in nucleus-nucleus collisions from SPS to LHC energies}

\author{Daiki Sekihata$^{1}$\thanks{e-mail: daiki.sekihata\_AT\_cern.ch}
\and Maurice Coquet$^{2}$\thanks{e-mail: maurice.coquet\_AT\_cern.ch}\\[1ex]
{\small\itshape $^{1}$University of Tsukuba, 1-1-1 Tennodai, Tsukuba, Ibaraki, Japan}\\
{\small\itshape $^{2}$Universit\'e Paris-Saclay, Centre d'Etudes de Saclay (CEA), IRFU,  D\'epartement de Physique Nucl\'eaire, Saclay, France}}

\date{}

\makeatletter
\long\def\@maketitle{%
  \newpage\null\vskip 1em
  \begin{center}%
    {\Large \bfseries \@title \par}\vskip 1.5em
    {\large \lineskip .5em \begin{tabular}[t]{c}\@author\end{tabular}\par}\vskip 1em
  \end{center}%
  \begingroup\@twocolumnfalse\small
\renewcommand{\abstractname}{} \begin{abstract}
  The dilepton invariant mass spectrum produced in ultrarelativistic nucleus-nucleus collisions is sensitive to thermal an pre-equilibrium electromagnetic radiation from the quark-gluon plasma, in which quarks and gluons are deconfined from hadrons. In order to isolate this signal in the mass region $M_{\ell\ell} < 10$ GeV$/c^{2}$, the contribution from the Drell-Yan (DY) process, produced by initial hard partonic scatterings, must be estimated and subtracted from the inclusive prompt dilepton spectrum. This requires a precise control of cold-nuclear-matter (CNM) effects which modify the DY production cross section regardless of presence of hot and dense QGP. In this work, we propose a hybrid approach to estimate DY production in nucleus-nucleus collisions by combining experimental measurements of DY production in proton-proton and proton-nucleus collisions, with isospin corrections calculated using free-proton parton distribution functions (PDFs). We investigate the double ratio $S_{\rm AA} = S_{\rm AA}^{\rm CNM} \times S_{\rm AA}^{\rm iso}$, which quantifies deviations from binary scaling due to CNM and isospin effects in nucleus-nucleus collisions. To this end, we calculate DY production using perturbative QCD calculations, at SPS, SMOG2 and LHC energies. At LHC energies, where the probed Bjorken-$x$ is small, $S_{\rm AA}$ remains close to unity for $M_{\ell\ell} \gtrsim 2$ GeV/$c^2$, and isospin corrections are negligible. In contrast, isospin corrections are found to be necessary at fixed-target energies, where larger $x$ values are probed, in order to reliably estimate DY production in nucleus-nucleus collisions.
  \end{abstract}\endgroup\vskip 1.5em}
\makeatother

\maketitle
\section{Introduction} \label{sec:introduction}
Dilepton production provides a unique probe of the strongly interacting matter produced in ultrarelativistic nucleus-nucleus collisions, known as the quark gluon plasma (QGP). Since leptons undergo negligible final-state interactions, they carry information about their production stage and can escape the medium with minimal modification. Furthermore, in contrast to photons, dileptons carry a Lorentz-invariant information encoded in their invariant mass. Thus, in nucleus-nucleus ($AA$) collisions, dileptons are particularly interesting observables to investigate the space-time evolution of the hot QGP produced in such collisions. In particular, thermal and pre-equilibrium radiation provides access to the thermalization dynamics of the QGP~\cite{Coquet:2023wjk,Coquet:2021gms,Coquet:2021lca,Churchill:2020uvk,Garcia-Montero:2024lbl,Wu:2024pba,Seck:2023oyt,Wu:2025iix,Gao:2026vxs,Wu:2026cih}.

An important contribution to the dilepton invariant-mass spectrum is the Drell-Yan (DY) process. At leading order (LO), DY production involves a quark and an antiquark which annihilate into a virtual photon, which subsequently decays into a lepton pair. This process is well established in perturbative QCD (pQCD)~\cite{Drell:1970wh, Altarelli:1979ub, Hamberg:1990np, Catani:2009sm, Melnikov:2006kv} and can provide access the partonic structure of hadrons and nuclei, in the collinear factorization picture.

In proton-proton collisions (pp), DY measurements provide important constraints on quark and antiquark parton distribution functions (PDFs)~\cite{Gao:2017yyd}, while comparisons with proton-nucleus collisions (pA) allow to investigate modifications of these distributions in a nuclear environement~\cite{Arleo:2025oos}. Due to its colorless final state, DY production provides a clean probe of the initial-state partonic structure and can be used to access complementary information on both collinear PDFs and transverse-momentum-dependent parton distribution functions (TMD PDFs)~\cite{Bacchetta:2017gcc, Bacchetta:2022awv}. At LO, the longitudinal momentum fractions of the incoming partons are related to the dilepton invariant mass $M_{\ell\ell}$, rapidity $y_{\ell\ell}$, and to the nucleon-nucleon center-of-mass energy $\sqrt{s_{\rm NN}}$
\begin{equation}\label{eq:x12}
    x_{1,2} = \frac{M_{\ell\ell}}{\sqrt{s_{\rm NN}}}e^{\pm y_{\ell\ell}}
\end{equation}
where indices 1 and 2 refer to partons originating from the incoming beams, going in longitudinal direction (beam 1) or opposite to the longitudinal direction (beam 2). Thus, DY production is particularly sensitive to PDFS at small $x$ at LHC energies and forward rapidities, while SPS and RHIC measurements provide complementary access to larger $x$ regions.

Understanding the partonic structure of nuclei is essential to establish a baseline for dilepton production in $AA$ collisions. In particular, the extrapolation of DY production from $pp$ and $pA$ to $AA$ collisions is not necessarily described by a simple scaling with the number of binary nucleon-nucleon collisions, $N_{\rm coll}$. Indeed, such a scaling would assume that the partonic structure of bound nucleons is identical to that of free nucleons. However, DY production can be modified by nuclear effects already present in the initial state. These effects include cold-nuclear-matter (CNM) effects~\cite{Arleo:2025oos, Klasen:2023uqj}, which are modifications of parton distribution functions inside the bound nucleons, such as shadowing, antishadowing and the EMC effect, and isospin effects, which arise from the different partonic compositions of protons and neutrons, independently of any nuclear modifications of the PDFs~\cite{Kang:2008wv, Arleo:2015qiv}.

Earlier fixed-target experiments measured DY production on nuclear targets. At SPS, the NA10 experiment used pion beams and observed nuclear modifications of DY production consistent with the EMC effect~\cite{NA10:1987hho, NA10:1987azm}. The E772 and E866 experiments at Fermilab then used proton beams~\cite{Alde:1990im,NuSea:1999egr}. At SPS, NA50 measured DY production with proton beam at 450 GeV, observing that the cross section scales with the target mass number $A$, once isospin corrections are taken into account~\cite{NA50:2003pvd}. Measurements in collider mode of high-mass DY production in pPb collisions have also been performed by CMS~\cite{CMS:2021ynu}, demonstrating the potential of electroweak probes to investigate nuclear parton distributions. More recently, experimental strategies for low-mass dimuon DY measurements have been developed, including methods to improve the separation of prompt dileptons from the large correlated background originating from semileptonic heavy-flavor decays~\cite{Arata:2026suo}. Such measurements are particularly challenging at LHC energies, where heavy-flavor production constitutes a major background to prompt dilepton production.

Precise measurements of low-mass DY production are an important objective for several experimental programs. At the LHC, these include ALICE~\cite{ALICE:2022wpn}, LHCb Upgrade I~\cite{LHCb:2023hlw}, ALICE 3~\cite{Adamova:2019vkf,ALICE:2025njq} and LHCb Upgrade II~\cite{LHCb:2018roe,Vagnoni:2025vmf}. At lower collision energies, NA60+/DiCE~\cite{NA60DiCE:2025qra,Ahdida:2932302} at the SPS also provides opportunities to investigate dilepton production in the low-mass region.

In this work, we investigate the impact of CNM ans isospin effects on low-mass DY dilepton production in $AA$ collisions, from SPS to LHC energies. In particular, we study the impact of nuclear modifications of parton distributions on DY invariant-mass distributions with the aim of quantifying deviations from binary-collision scaling. To this end, we propose an approach that combines experimental DY measurements in $pp$ and $pA$ collisions with isospin corrections to estimate production in $AA$ collisions. By establishing the energy and kinematic dependence of these effects, this study provides a reference for future measurements of low-mass dilepton production and for the extraction of thermal and pre-equilibrium radiation in nucleus-nucleus collisions.

The paper is organized as follows. Sec.\ref{sec:npdfs} introduces the nuclear parton distribution functions (nPDFs) considered in this work and discusses their features and uncertainties. Sec.\ref{sec:dy} presents the Drell–Yan process and the perturbative QCD framework used to perform the calculations shown in the next sections. In Sec.\ref{sec:saa}, we introduce the double ratio $S_{AA}$ and discuss its relevance to investigate how cold-nuclear-matter effects cancel between the $AA$ and $pA$/$Ap$ systems. Sec.\ref{sec:isospin} focuses on isospin effects and their contribution to the double ratio. In Sec.\ref{sec:results}, we present and discuss the results for collider and fixed-target energies, considering different collision systems and nPDF sets. Finally, Sec.\ref{sec:summary} summarizes our findings and their implications for the determination of Drell–Yan in $AA$ collisions.

\section{Nuclear PDFs} \label{sec:npdfs}
\begin{table*}[b]
  \centering
  \caption{Overview of the nPDF sets used in this work, including their names in the LHAPDF6~\cite{Buckley:2014ana} library. }
  \label{tab:npdfs}
  \begin{tabular*}{\linewidth}{@{\extracolsep{\fill}}l | lll@{}}
    \hline
    & Name & LHAPDF name & Proton reference \\
    \hline
    Lead
  & EPPS21~\cite{Eskola:2021nhw} & EPPS21nlo\_CT18Anlo\_Pb208 & CT18ANLO~\cite{Hou:2019efy} \\
  & nCTEQ26~\cite{nCTEQ:2026ewr}  & nCTEQ26\_208\_82 & nCTEQ26\_1\_1 \\
  & nCTEQ15HQ~\cite{Duwentaster:2022kpv}  & nCTEQ15HQ\_FullNuc\_208\_82 & nCTEQ15HQ\_FullNuc\_1\_1 \\
  & nNNPDF3.0~\cite{AbdulKhalek:2022fyi} & nNNPDF30\_nlo\_as\_0118\_A208\_Z82 & nNNPDF30\_nlo\_as\_0118\_p \\
  & TUJU21~\cite{Helenius:2021tof}  & TUJU21\_nlo\_208\_82 & TUJU21\_nlo\_1\_1 \\
  \hline  
    Oxygen
  & EPPS21~\cite{Eskola:2021nhw}  & EPPS21nlo\_CT18Anlo\_O16 & CT18ANLO~\cite{Hou:2019efy} \\
  & nCTEQ26~\cite{nCTEQ:2026ewr}  & nCTEQ26\_16\_8 & nCTEQ26\_1\_1 \\
  & nCTEQ15HQ~\cite{Duwentaster:2022kpv}  & nCTEQ15HQ\_FullNuc\_16\_8 & nCTEQ15HQ\_FullNuc\_1\_1 \\
  & nNNPDF3.0~\cite{AbdulKhalek:2022fyi} & nNNPDF30\_nlo\_as\_0118\_A16\_Z8 & nNNPDF30\_nlo\_as\_0118\_p \\
  & TUJU21~\cite{Helenius:2021tof}  & TUJU21\_nlo\_16\_8 & TUJU21\_nlo\_1\_1 \\
  \hline
  Argon
  & EPPS21~\cite{Eskola:2021nhw}  & EPPS21nlo\_CT18Anlo\_Ar40 & CT18ANLO~\cite{Hou:2019efy} \\
  & nCTEQ26~\cite{nCTEQ:2026ewr}  & nCTEQ26\_40\_18 & nCTEQ26\_1\_1 \\
  \hline
  \end{tabular*}
\end{table*}

The partonic structure of the nucleon bound inside a nucleus differs from that of a free proton or neutron. These modifications are described by nuclear parton distributions functions (nPDFs). These nPDFs depend on the parton longitudinal momentum fraction $x$, and the hard scale of the process $Q$. They are determined through global analysis of experimental data of different processes, including deep-inelastic scattering (DIS), DY production, and electroweak boson production in $pA$ collisions~\cite{Arleo:2025oos, Klasen:2023uqj}. Some nPDF parametrizations, such as nCTEQ15HQ, also include open heavy-flavor and quarkonium production data from the LHC, in particular measurements at forward rapidity by LHCb~\cite{Duwentaster:2022kpv}.

\begin{figure*}[htbp]
    \centering
    \includegraphics[scale=0.42]{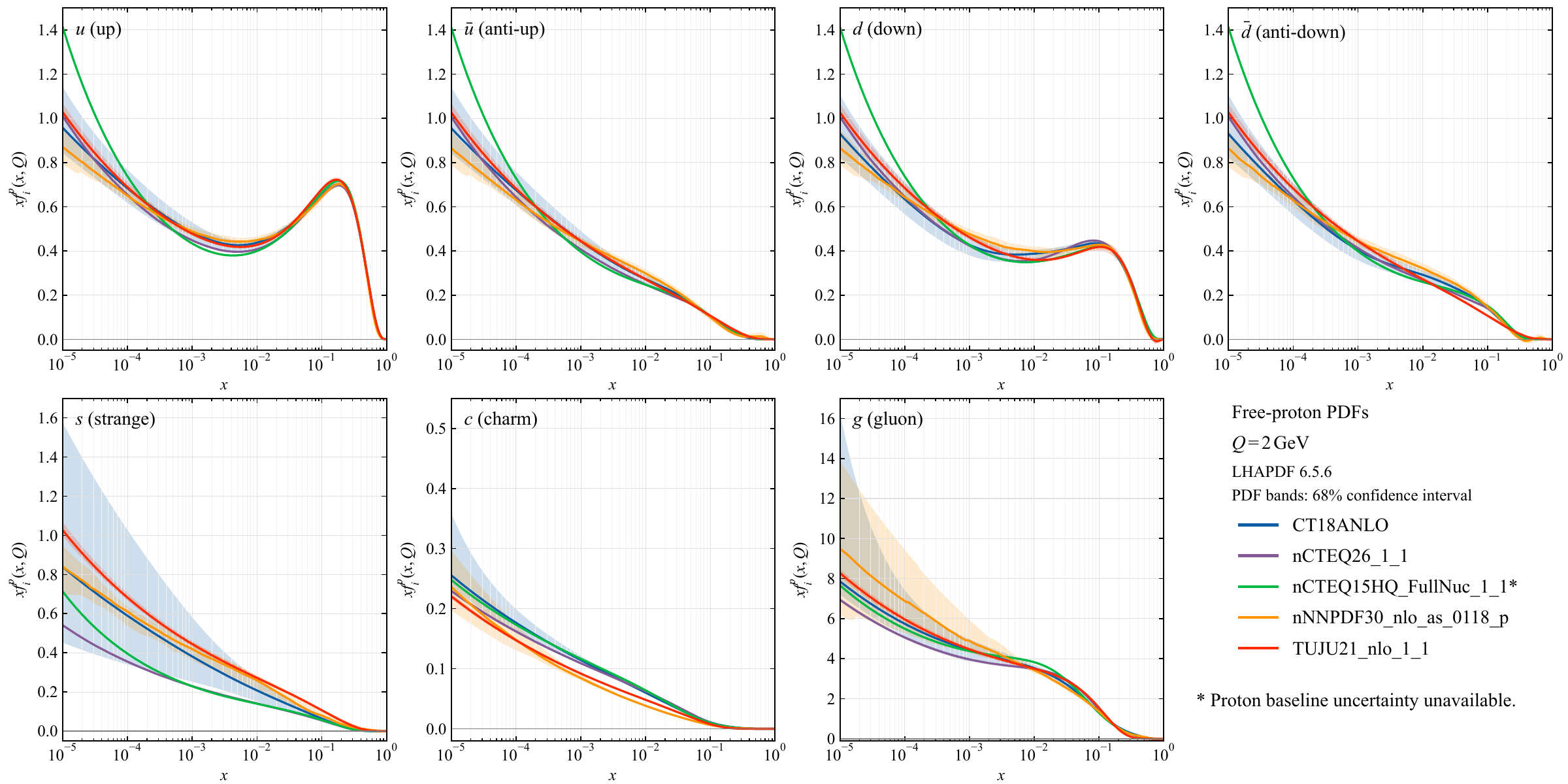}
    \caption{Free-proton PDFs as a function of $x$ at $Q$ = 2 GeV. The bands correspond to the 68\% confidence interval.}
    \label{fig:free_proton_pdfs}
\end{figure*}

Fig.~\ref{fig:free_proton_pdfs} shows the free-proton PDFs at $Q=2$ GeV as a function of $x$. The different parton flavors show different behaviors over the plotted kinematic range. In particular, gluons and sea quarks dominate the distribution at small $x$, while valence quarks become increasingly important at larger $x$. The uncertainty bands also illustrate the varying precision of the estimation of these distributions among the different global analysis.

The nuclear modification of a given parton distribution is quantified through the ratio
\begin{equation}
    R_{i}^{A}(x, Q) = \frac{f_{i}^{A}(x, Q)}{f_{i}^{A, \mathrm{free}}(x, Q)}
\end{equation}
where $f_{i}^{A}(x, Q)$ denotes the PDFs of parton flavor $i$ in a nucleon bounded in a nucleus of mass number $A$, and $f_{i}^{A, \mathrm{free}}(x, Q)$ is a free-nucleon reference, obtained as a weighted average of PDFs of free proton and neutron. Deviations of $R_{i}^{A}$ from unity reflect the modification of parton distributions induced by nuclear environment, known as CNM effects. These are conventionally classified into several kinematic regions: shadowing at small $x$, antishadowing at intermediate $x$, the EMC effect at moderately large $x$, and Fermi motion for $x$ very close to 1.

\begin{figure*}[htbp]
    \centering
    \includegraphics[scale=0.42]{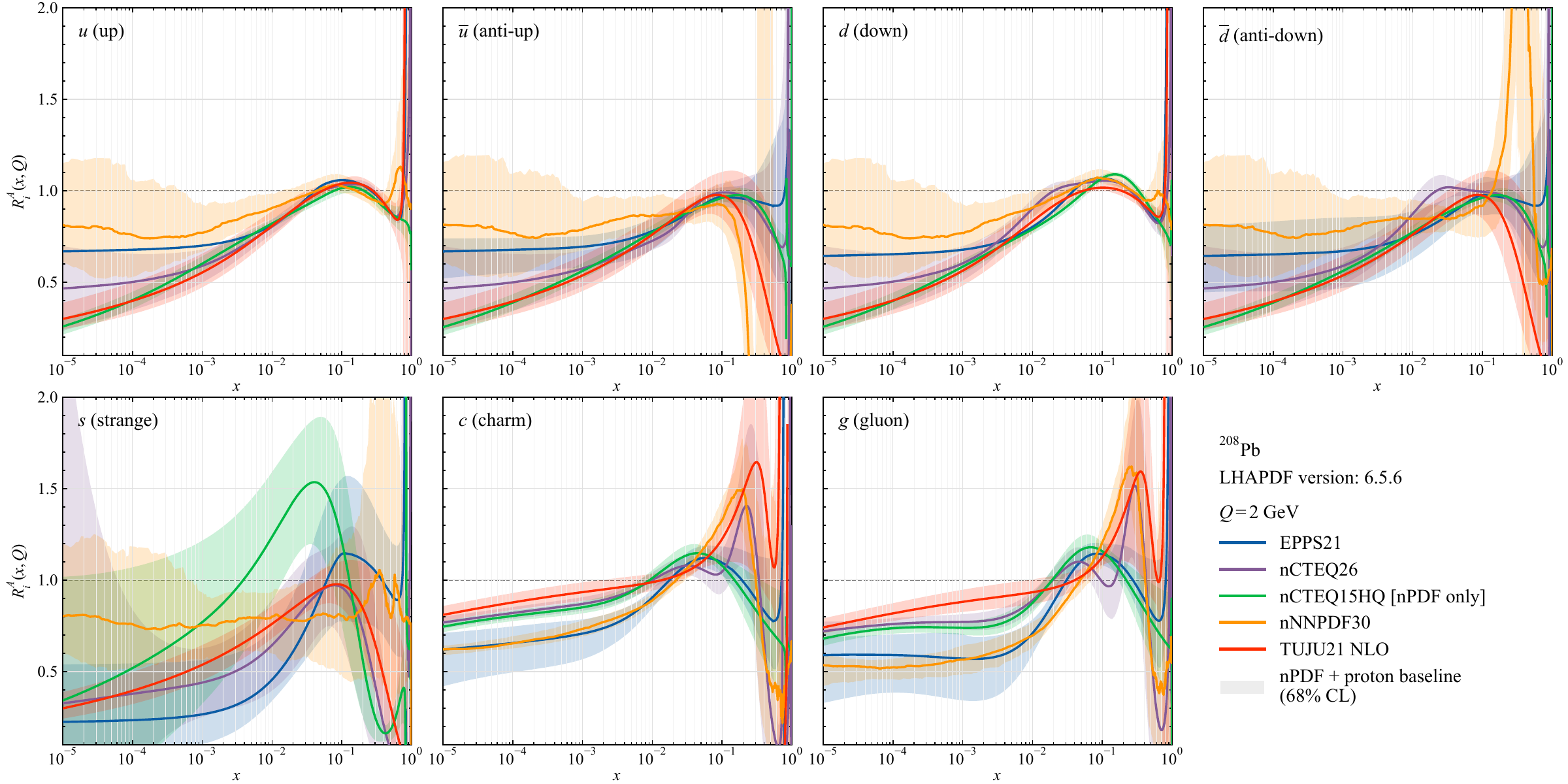}
    \caption{The nuclear modification as a function of $x$ for lead nucleus at $Q$ = 2 GeV with respect to the corresponding free-proton PDF. The bands correspond to the 68\% confidence interval.}
    \label{fig:nPDF_ratio_Pb208}
\end{figure*}

\begin{figure*}[htbp]
    \centering
    \includegraphics[scale=0.42]{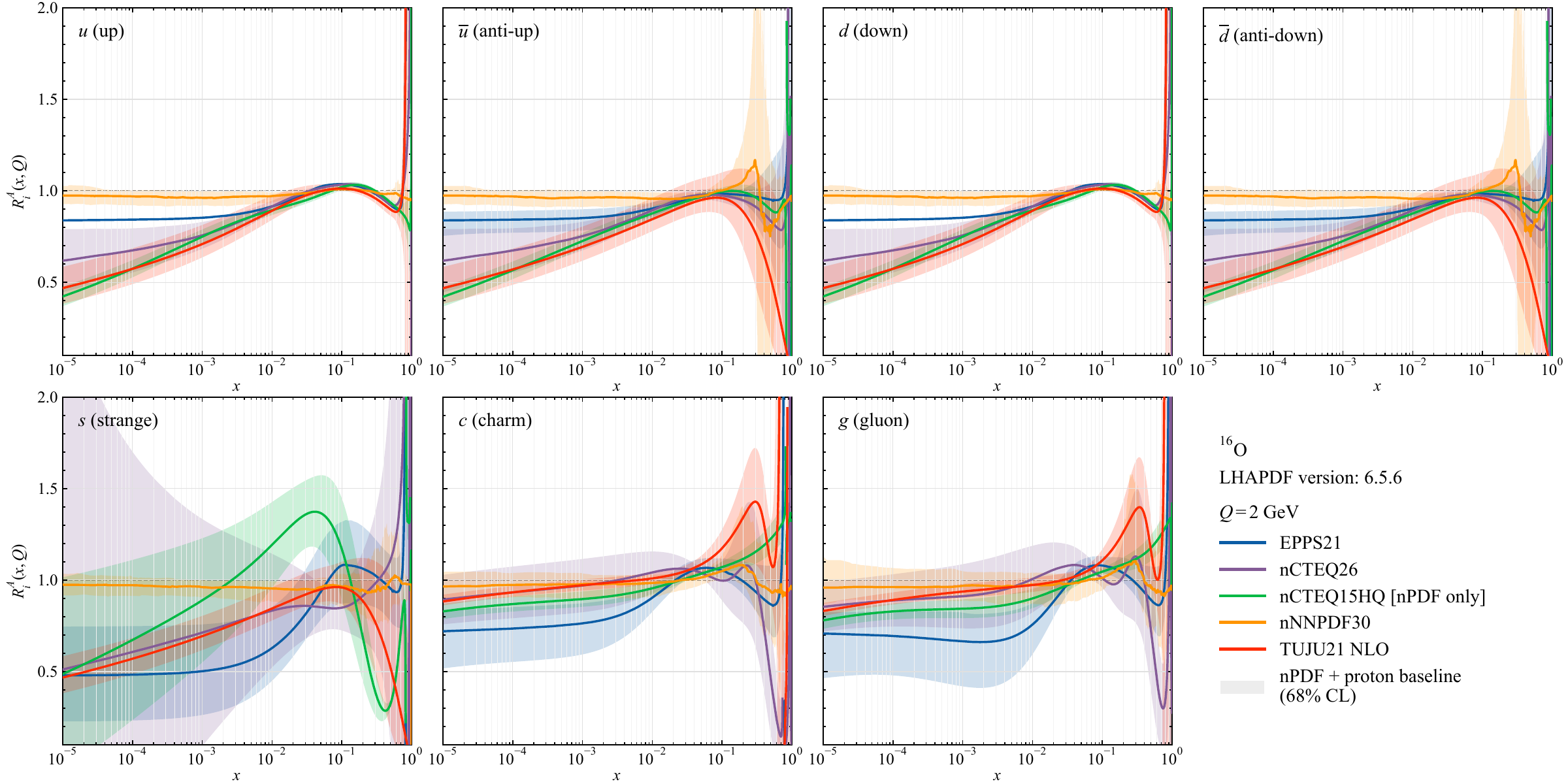}
    \caption{The nuclear modification as a function of $x$ for oxygen nucleus at $Q$ = 2 GeV with respect to the corresponding free-proton PDF. The bands correspond to the 68\% confidence interval.}
    \label{fig:nPDF_ratio_O16}
\end{figure*}

Fig.~\ref{fig:nPDF_ratio_Pb208} shows the nuclear modification for lead $^{208}$Pb at $Q=2$ GeV, obtained from different nPDF parameterizations. As can be seen, these different parameterizations exhibit substantial differnces and uncertainties in regions where experimental data remain limited, such as small and very high $x$. A corresponding comparison for oxygen $^{16}$O is shown in Fig.~\ref{fig:nPDF_ratio_O16}, illustrating the dependence of nuclear modification on the mass number. 

In this work, we consider five nPDF parameterizations: EPPS21~\cite{Eskola:2021nhw}, nCTEQ26~\cite{nCTEQ:2026ewr}, nCTEQ15HQ~\cite{Duwentaster:2022kpv}, nNNPDF3.0~\cite{AbdulKhalek:2022fyi}, and TUJU21~\cite{Helenius:2021tof}. All PDF sets are accessed through the LHAPDF6 library~\cite{Buckley:2014ana}. Their respective names, together with the corresponding free-proton reference sets are summarized in Table.~\ref{tab:npdfs}. We refer readers to a recent review in Ref.~\cite{Klasen:2023uqj} for an overview of currently available nPDFs and their differences. The uncertainty associated with each nPDF parameterization is evaluated using its corresponding uncertainty members and expressed at the 68\% confidence level, represented with shaded bands in the figures. A specificity of the TUJU21 nPDF set is that the sea quarks ($\bar{u}$, $\bar{d}$ and $s$) are constrained to be identical. The comparison of different nPDF parameterization provides a way to quantify the uncertainties associated with nuclear modifications and to investigate their impact on low-mass DY production.

\section{Drell-Yan process} \label{sec:dy}
The DY process is described in the framework of collinear factorization, in which the hadronic cross section is expressed as a convolution of PDFs and hard, perturbative partonic cross sections~\cite{Collins:1989gx}. For a collision involving two hadrons, $A$ and $B$, the differential cross section can be schematically written as
\begin{equation}
\begin{aligned}
    \mathrm{d}\sigma^{AB} = \sum_{i,j} &f_i^A(x_1, \mu_F) f_j^B(x_2, \mu_F)
    \\
    &\otimes \mathrm{d}\hat{\sigma}_{ij}(x_1,x_2,M_{\ell\ell}, \mu_F,\mu_R)
\end{aligned}
\end{equation}
where $f_i^A$ and $f_j^B$ denote the PDFs of partons $i$ and $j$ in each of the two hadrons and $\hat{\sigma}_{ij}$ is the partonic cross section, which can be computed perturbatively in powers of $\alpha_S$. The scales $\mu_F$ and $\mu_R$ are respectively the factorization and renormalization scales. Their dependence appears from the truncation of the perturbative series at finite order. The variations of these scales around a reference hard scale introduce an uncertainty related to missing higher order corrections, in addition to nPDF uncertainties, designated as scale uncertainties. In this work, the central scale is set the dilepton mass $M_{\ell\ell}$, while the scale uncertainties are evaluated from the envelope of the cross sections obtained by varying independently $\mu_F$ and $\mu_R$ among the values $0.5\cdot M_{\ell\ell}, M_{\ell\ell}, 2\cdot M_{\ell\ell}$.

At LO, DY production consists of quark-antiquark annhilation in a virtual photon $q\bar{q}\rightarrow\gamma^{*}\rightarrow\ell^+\ell^-$. In the low-mass region ($M_{\ell\ell} < 10~\mathrm{GeV}/c^2$) considered in this work, contributions from off-shell $Z$-boson exchange to this process can be neglected~\cite{Gauld:2021pkr,Ball:2022qtp}. The LO cross section, differential in dilepton mass and rapidity, can then be written as
\begin{equation}\label{eq:dy-lo}
\begin{aligned}
    \frac{\mathrm{d}^2\sigma_{LO}^{AB}}{\mathrm{d}M_{\ell\ell}^2\mathrm{d}y_{\ell\ell}} = \frac{4\pi\alpha^2}{9M_{\ell\ell}^2 s_{NN}}&\sum_q e_q^2 [q_A(x_1, \mu_F)\bar{q}_B(x_2,\mu_F) 
    \\
    &+ \bar{q}_A(x_1, \mu_F)q_B(x_2,\mu_F)],
\end{aligned}
\end{equation}
where $\alpha$ is the electromagnetic coupling, $e_q$ is the electric charge of quark flavor $q$, and $s_{NN}$ is the squared center-of-mass energy per nucleon pair. At LO, the produced lepton pair has zero transverse momentum $p_{\rm T,\ell\ell}=0$, because no other partons are produced in the final state. Eq.\ref{eq:dy-lo} illustrates the sensitivity of the DY cross section to the quark and antiquark distributions in the colliding hadrons, and thus, to the nuclear modifications of these distributions.

Beyond LO, perturbative QCD corrections appear through real parton emissions and virtual contributions to the Born cross section. At next-to-leading order (NLO), corrections include the processes $q\bar{q}\rightarrow\gamma^* g$, $qg\rightarrow\gamma^* q$ and $\bar{q}g\rightarrow\gamma^* \bar{q}$. The latter two channels introduce sensitivity to the gluon distribution. Furthermore, these contributions generate a non-zero transverse momentum of the dilepton pair. At higher-order, perturbative corrections further improve the theoretical description of DY production, and generally reduce the dependence on factorization and renormalization scales. 
However, at small dilepton transverse momentum, fixed-order calculations become unreliable because of large logarithmic terms of the form $\ln(M^2/p_{\rm T}^2)$. These terms arise from soft and collinear gluon emissions. The treatment of these large logarithms requires an all-order resummation in perturbation theory~\cite{Collins:1984kg}.

In this work, DY cross sections are calculated using the software DYTurbo 1.4.2~\cite{Camarda:2019zyx}. It implements fixed-order calculations up to $\rm N^3LO$ and can perform logarithm resummation up to $\rm N^3LL$, matched to the fixed-order calculation. However, we focus here on dilepton invariant-mass distributions, integrated over the transverse momentum $p_{\rm T,\ell\ell}$. Thus, the resummation calculations are not required for the observables we consider, and we rely on fixed-order perturbative calculations. In particular, we perform  calculations at NLO, in $pp$, $pA$ and $AA$ collisions.

\begin{figure*}[htbp]
    \centering
    \includegraphics[scale=0.42]{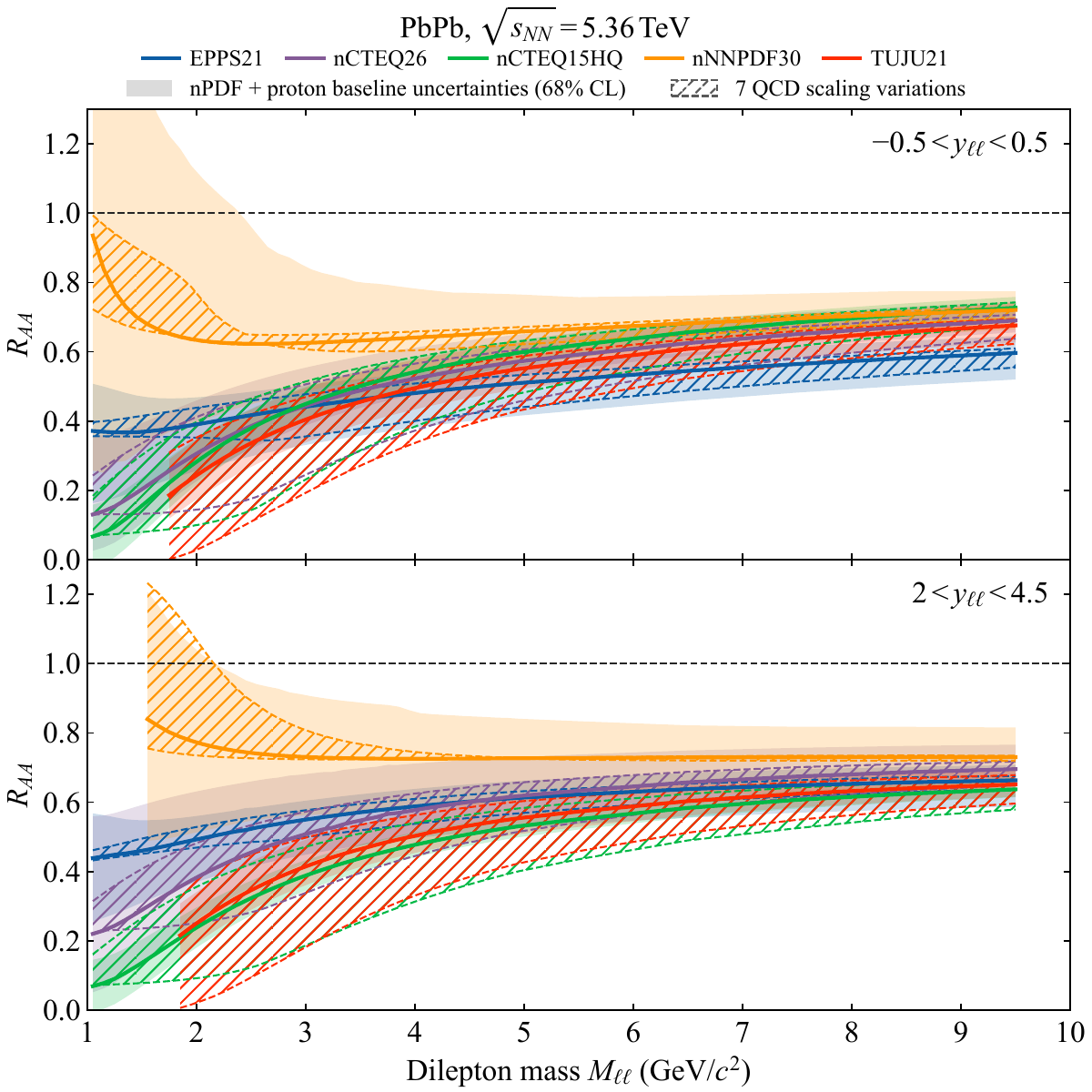}
    \includegraphics[scale=0.42]{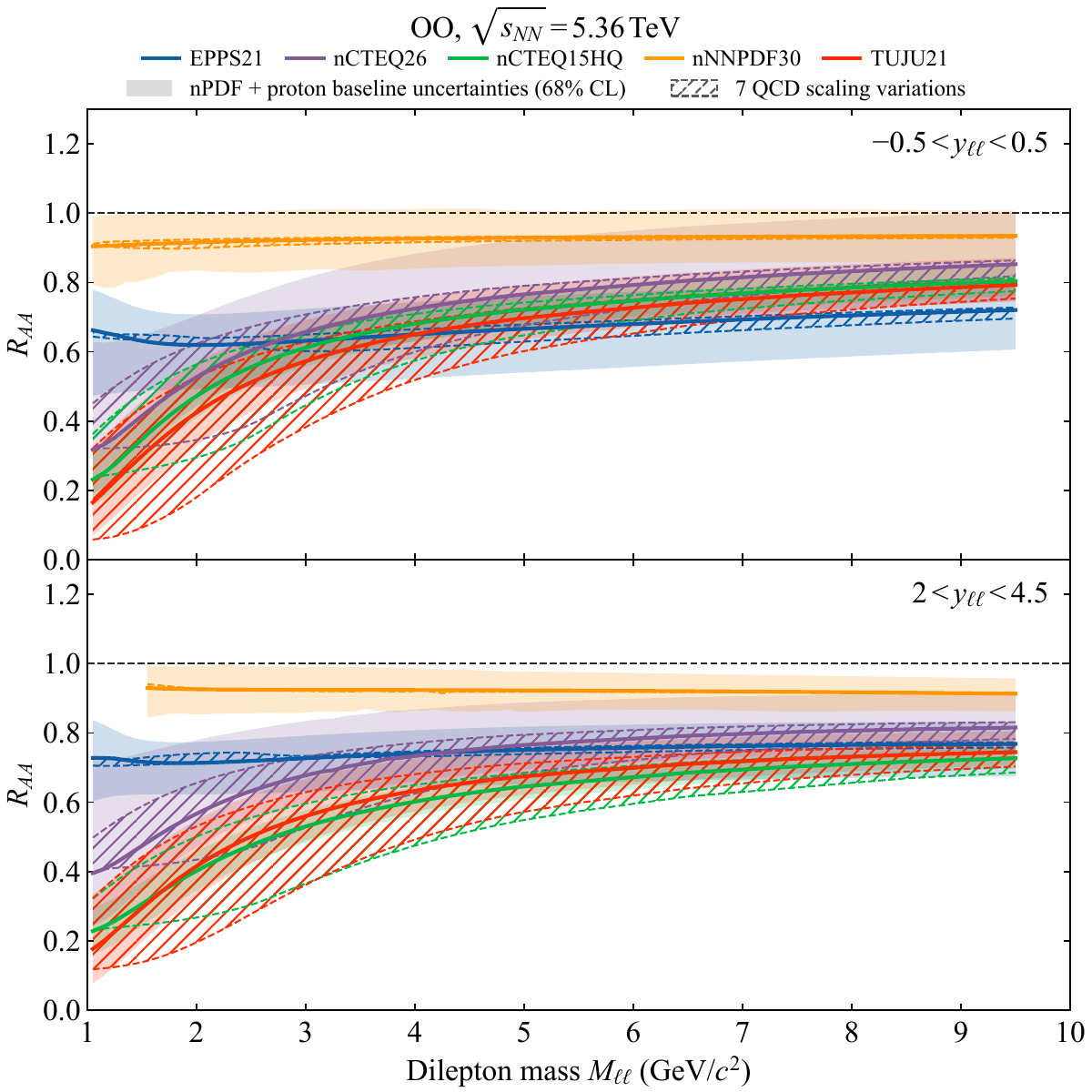}
    \caption{The nuclear modification factor $R_{AA}$ at midrapidity (top) and forward rapidity (bottom) in PbPb (left) and OO (right) collisions at $\sqrt{s_{\rm NN}}$ = 5.36 TeV.}
    \label{fig:RAA_PbPb_5360GeV}
\end{figure*}

\begin{figure}[htbp]
    \centering
    \includegraphics[scale=0.42]{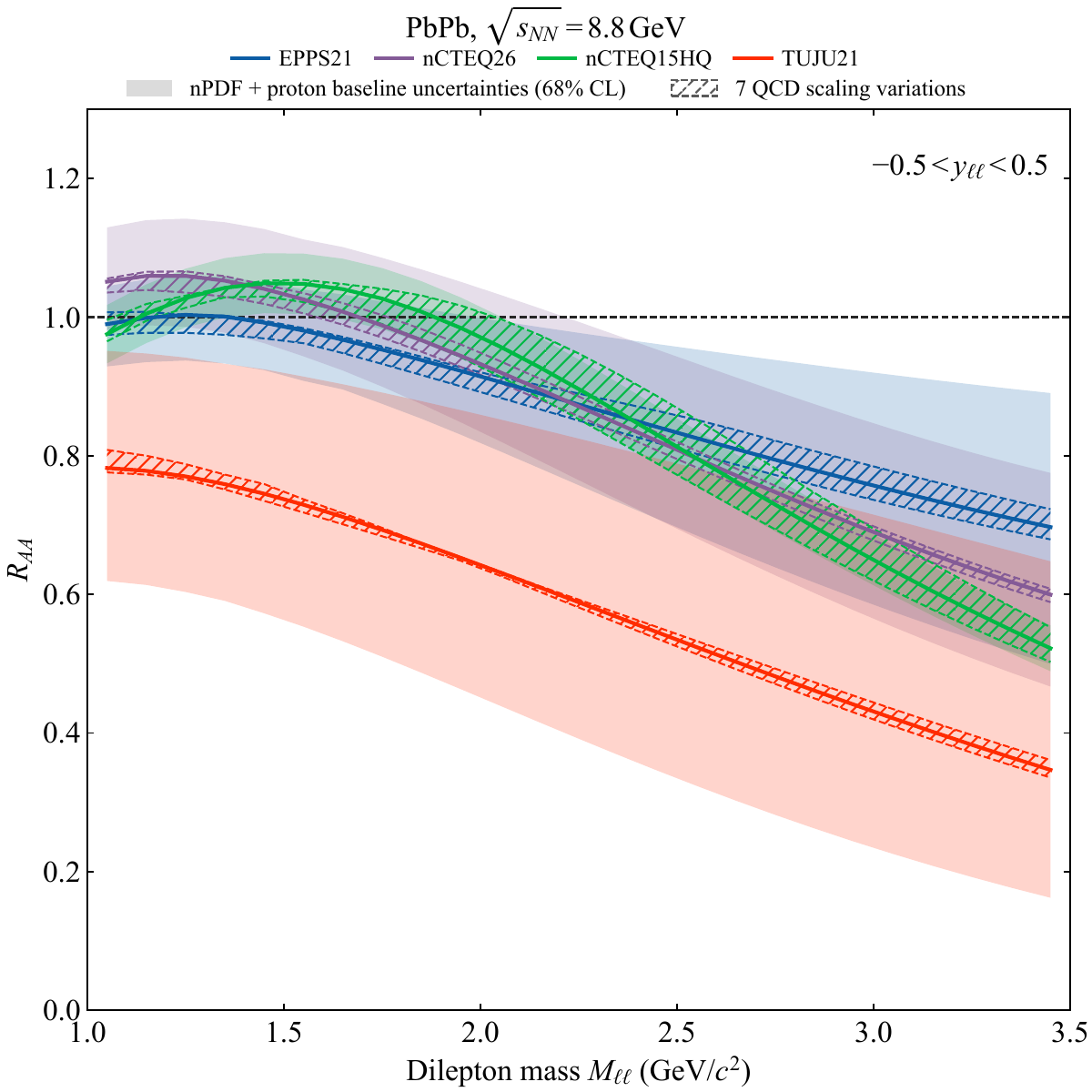}
    \caption{The nuclear modification factor $R_{AA}$ at midrapidity in PbPb collisions at $\sqrt{s_{\rm NN}}$ = 8.8 GeV.}
    \label{fig:RAA_PbPb_8.8GeV}
\end{figure}

\section{Cancellation of CNM effects} \label{sec:saa}
One way to constrain cold-nuclear-matter effects in DY production in $AA$ is to construct a double ratio from nuclear modification factors $R_{pA}$ in pA collisions and $R_{AA}$ in AA collisions. Assuming that the nuclear modifications in $AA$ collisions can be factorized into independent contributions from the two nuclei, this ratio is expected to be close to unity. We define this ratio as
\begin{equation}
    S_{AA}(y_{\ell\ell} = y_{0}) = \frac{R_{AA}(y_{\ell\ell} = y_{0})}{R_{pA}(y_{\ell\ell} = y_{0}) \times R_{pA}(y_{\ell\ell} = -y_{0})}.
\end{equation}
where the two $pA$ nuclear modification factors correspond to opposite rapidities. This allows to use nuclear effects in $pA$ as reference to estimate them in $AA$ collisions. The nuclear modification factor is defined as
\begin{equation}
R_{AA} = \frac{d^{3}N_{AA}^{\rm DY}/dM_{\ell\ell} dp_{\rm T,\ell\ell} dy_{\ell\ell}}{\langle T_{AA} \rangle \times d^{3}\sigma_{pp}^{\rm DY}/dM_{\ell\ell} dp_{\rm T,\ell\ell} dy_{\ell\ell}},
\end{equation}
and
\begin{equation}
R_{pA} = \frac{d^{3}\sigma_{pA}^{\rm DY}/dM_{\ell\ell} dp_{\rm T,\ell\ell} dy_{\ell\ell}}{A \times d^{3}\sigma_{pp}^{\rm DY}/dM_{\ell\ell} dp_{\rm T,\ell\ell} dy_{\ell\ell}},
\end{equation}
where $\langle T_{AA} \rangle$ is nuclear overlap in a given centrality class determined by the Glauber model~\cite{dEnterria:2020dwq}, $N_{AA}^{\rm DY}$ is the  DY yields in AA collisions, $\sigma_{\rm pp(pA)}^{\rm DY}$ is DY cross section in $pp$($pA$) collisions, respectively.

The DY nuclear modification factor $R_{AA}$, calculated with DYTurbo, is shown in Fig.\ref{fig:RAA_PbPb_5360GeV} (left) for PbPb in collider mode at $\sqrt{s_{NN}}=5.36$ TeV, and (right) for OO at the same collision energy. In both cases, two rapidity ranges are considered: midrapidity ($-0.5 < y_{\ell\ell} < 0.5$) (top) and forward rapidity ($2 < y_{\ell\ell} < 4.5$) (bottom). Nuclear effects are expected to lead to a suppression of DY in AA collisions compared to pp, $R_{AA} < 1$. This suppression extends over the full considered mass range, and gets stronger at low mass, with the exception of nNNPDF3.0, which exhibits a different mass dependence. Similar results are shown in Fig.\ref{fig:RAA_PbPb_8.8GeV} for PbPb collisions at SPS energy, $\sqrt{s_{NN}}=8.8$ GeV. In this case, DY suppression gets weaker at low mass, and reaches $R_{AA}=1$ for EPPS21, and even a slight enhancement for nCTEQ15HQ and nCTEQ26. The relative importance of scale and nPDF uncertainties also depends on the parameterization and collision energy. At LHC energies, scales uncertainties dominate over nPDF uncertainties for TUJU21 and nCTEQ15HQ, while the opposite is observed for nNNPDF3.0 and EPPS21. At SPS energies, nPDF uncertainties dominate over scale uncertainties for all nPDF parametrization considered.

The main goal of this study is to quantify how much of these nuclear effects, expected in $R_{AA}$, can be constrained using measurements in $pA$ collision. Indeed, in $pA$ collisions, one parton entering the hard process comes from the proton and while the other comes from the nucleus. In $AA$ collisions they enter on both beams, within each partonic contribution. Under the assumption that nuclear modifications for each of the incoming parton can be factorized, the effects in $AA$ collisions could be estimated as the product of the modifications measured in $pA$ and $Ap$ collisions. However, because these modifications depend on parton flavor and momentum fraction, the product of the two single-beam correction factors can, in general, differ from the correction obtained by modifying both beams before summing over partonic channels and integrating over the bin. Deviations of $S_{AA}$ from unity thus quantify the breaking of this factorization assumption, and allow to estimate nuclear effects which are not captured by the product of the $pA$ and $Ap$ nuclear modifications.

A similar approach was used by the ALICE collaboration in Ref.~\cite{ALICE:2015sru} to quantify the deviation of $J/\psi$ suppression in $AA$ collisions compared to the one expected from CNM effects. This relies on the assumption that the shadowing mechanism affecting $J/\psi$ production in $AA$ collisions can be factorized as an independent product of the same effect in $pA$ and $Ap$ collisions~\cite{Vogt:2010aa, Ferreiro:2008wc}. The main advantage of this approach is that any CNM effects such as (anti-)shadowing and possible initial-state energy loss~\cite{Arleo:2015qiv,Arleo:2018zjw} are incorporated through the experimentally measured $pA$ nuclear modification factors.

In addition to CNM effects, DY production can also be affected by isospin effects, which are modifications of the cross sections due to the different partonic compositions of protons and neutrons, on which will elaborate in Sec.\ref{sec:isospin}.
To account for both effects, we factorize the double ratio as a product of a CNM and an isospin component: $S_{AA} = S_{AA}^{\rm CNM} \times S_{AA}^{\rm iso}$. In this work, we propose a hybrid approach in which the double ratio $S_{AA}$ is constrained experimentally using $pp$ and $pA$ data, while $S_{AA}^{\rm iso}$ is calculated using free nucleon PDFs. We can then isolate the CNM contribution as $S_{AA}^{\rm CNM} = S_{AA} / S_{AA}^{\rm iso}$. For gluon-involved processes such as heavy quark, high-$p_{\rm T}$ hadron, and jet productions, isospin effects are negligible, such that $S_{AA}^{\rm iso} = 1$. In this case, the approximation $S_{AA}\approx1$ corresponds to the assumption that CNM effects factorize, as was propoder for other hard probes in Ref.~\cite{Jonas:2026yoz}. For DY production, we instead relax we explicitly keep into account an isospin correction term, so that a factorization of CNM effects correspond to the case where $S_{AA}^{\rm CNM} = S_{AA}/S_{AA}^{\rm iso}\approx1$.

If this condition on factorization of CNM effects, then DY cross section in $AA$ collisions can be estimated from $pp$ and $pA$ reference measurements according to
\begin{equation}\label{eq:dy-xsec-AA}
\begin{aligned}
\frac{d^{2}N_{AA}^{\rm DY}}{dM_{\ell\ell} dy_{\ell\ell}} &\approx S_{AA}^{\rm iso} \times R_{pA}(y_{\ell\ell}=y_{0}) R_{pA}(y_{\ell\ell}=-y_{0}) \\
&\quad {} \times \langle T_{AA} \rangle \frac{d^{2}\sigma_{pp}^{\rm DY}}{dM_{\ell\ell}dy_{\ell\ell}}.
\end{aligned}
\end{equation}
The formula in Eq.\ref{eq:dy-xsec-AA} is the basis of the hybrid approach to estimate DY production in $AA$, which we investigate in this work.

\section{Isospin correction}\label{sec:isospin}
Even in the absence of any CNM effects, the $pA$ nuclear modification factor $R_{\rm pA}$ can deviate from unity because the $u$ and $d$ quark and antiquark distributions of the proton are different. This is an effect known as the isospin effect~\cite{Kang:2008wv, Arleo:2015qiv}.

\begin{figure*}[htbp]
    \centering
    \includegraphics[scale=0.42]{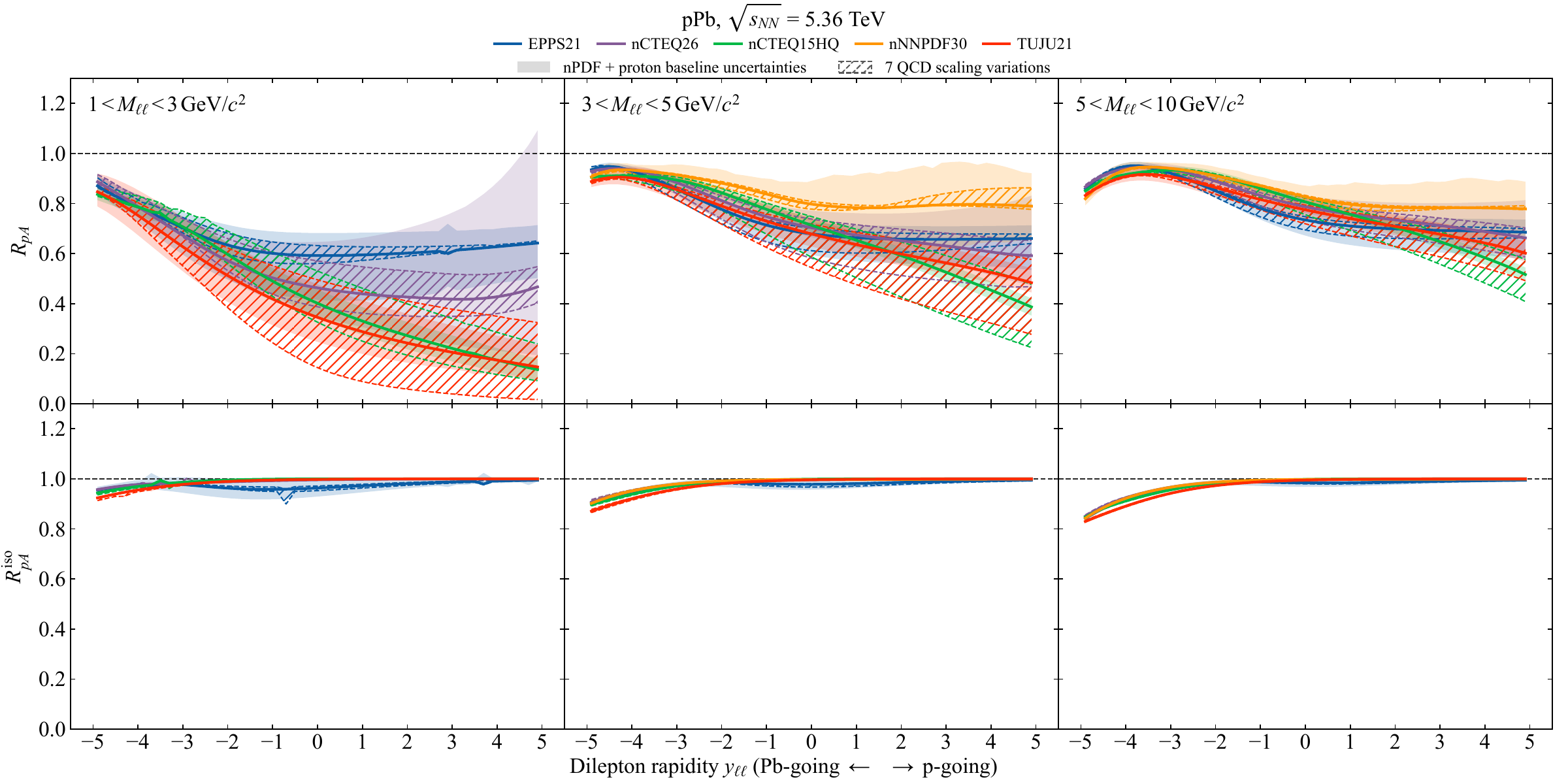}
    \caption{$R_{pPb}$ (top) and $R_{pPb}^{\rm iso}$ (bottom) as a function of dilepton rapidity $y_{\ell\ell}$ in center-of-mass frame in pPb collisions at $\sqrt{s_{\rm NN}}$ = 5.36 TeV.}
    \label{fig:RpPb-iso-LHC}
\end{figure*}

\begin{figure*}[htbp]
    \centering
    \includegraphics[scale=0.42]{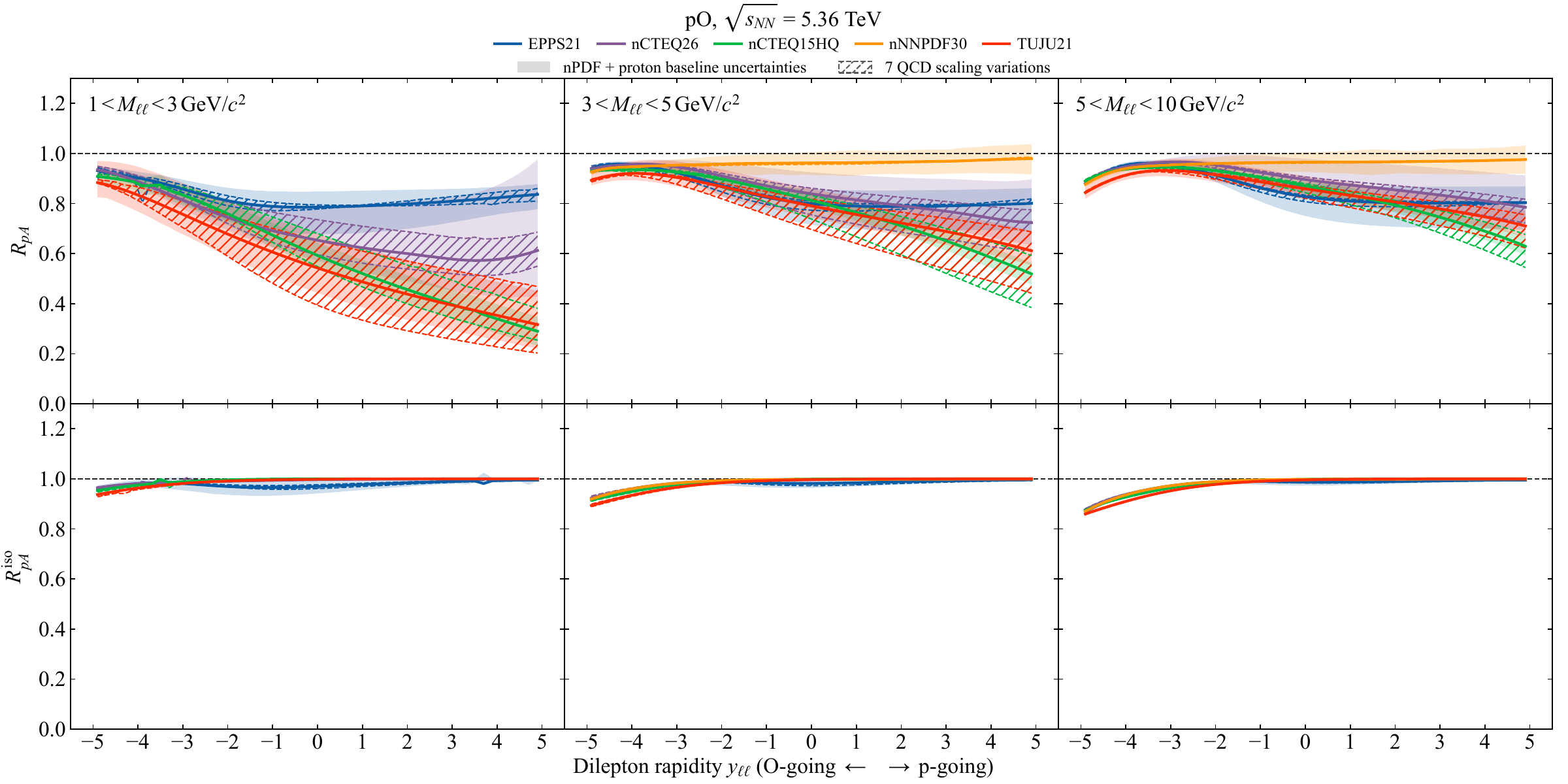}
    \caption{$R_{\rm pO}$ (top) and $R_{\rm pO}^{\rm iso}$ (bottom) as a function of dilepton rapidity $y_{\ell\ell}$ in center-of-mass frame in pO collisions at $\sqrt{s_{\rm NN}}$ = 5.36 TeV.}
    \label{fig:RpO-iso-LHC}
\end{figure*}

To isolate the effect of nucleon flavor composition, we construct isospin-only PDFs from each free-proton PDF set. Assuming isospin symmetry, a neutron is the isospin reflection of a proton, $u^{n}=d^{p}$, $d^{n}=u^{p}$, $\bar u^{n}=\bar d^{p}$ and $\bar d^{n}=\bar u^{p}$, while the remaining parton distributions are unchanged. For each PDF member $k$, the free-neutron PDFs are therefore obtained by interchanging $u\leftrightarrow d$ and $\bar u\leftrightarrow\bar d$. For a nucleus with $Z$ protons and mass number $A$, the resulting per-nucleon PDF for parton $i$ is
\begin{equation}\label{eq:free-pdf}
f_{i,k}^{A,\mathrm{free}}(x,Q) =\frac{Z}{A}f_{i,k}^{p}(x,Q) +\frac{A-Z}{A}f_{i,k}^{n}(x,Q).
\end{equation}
For $^{208}\mathrm{Pb}$ ($^{16}\mathrm{O}$), the proton and neutron weights are $82/208$ ($8/16$) and $126/208$ ($8/16$), respectively.

To illustrate the impact of this effect on $R_{pPb}$, we consider the LO expression in Eq.~\eqref{eq:dy-lo}. We assign the proton to beam 1 and the nucleus to beam 2. Throughout this section, $u$, $\bar u$, $d$ and $\bar d$ denote free-proton PDFs. Under the isospin symmetry assumption, the strangeness contribution is identical in $pp$ and $pn$ collisions: it dilutes the isospin effect without changing its sign. Thus we keep only the $u$ and $d$ flavors for the following illustrative discussion. The proton-proton cross section can be schematically written as
\begin{equation}\label{eq:sigma-pp}
\begin{aligned}
\sigma_{pp}&\propto\frac{4}{9}\Big[u(x_1)\bar u(x_2)+\bar u(x_1)u(x_2)\Big]\\
&\quad{}+\frac{1}{9}\Big[d(x_1)\bar d(x_2)+\bar d(x_1)d(x_2)\Big]
\end{aligned}
\end{equation}
Applying the isospin interchange on beam 2 gives the proton--neutron cross section,
\begin{equation}\label{eq:sigma-pn}
\begin{aligned}
\sigma_{pn}&\propto\frac{4}{9}\Big[u(x_1)\bar d(x_2)+\bar u(x_1)d(x_2)\Big]\\
&\quad{}+\frac{1}{9}\Big[d(x_1)\bar u(x_2)+\bar d(x_1)u(x_2)\Big]
\end{aligned}
\end{equation}

The isospin-only pPb cross section is constructed by inserting the free-nucleon PDF expression of Eq.~\eqref{eq:free-pdf} in the LO cross section. It is then expressed as
\begin{equation}\label{eq:sigma-pPb-iso}
\sigma_{pPb}^{\rm iso}=\frac{Z}{A}\,\sigma_{pp}+\frac{A-Z}{A}\,\sigma_{pn}
\end{equation}
and the corresponding nuclear modification factor,
\begin{equation}\label{eq:RpPb-iso}
R_{pPb}^{\rm iso}=\frac{Z}{A}+\frac{A-Z}{A}\,\frac{\sigma_{pn}}{\sigma_{pp}}
\end{equation}

\begin{figure}[htbp]
    \centering
    \includegraphics[scale=0.42]{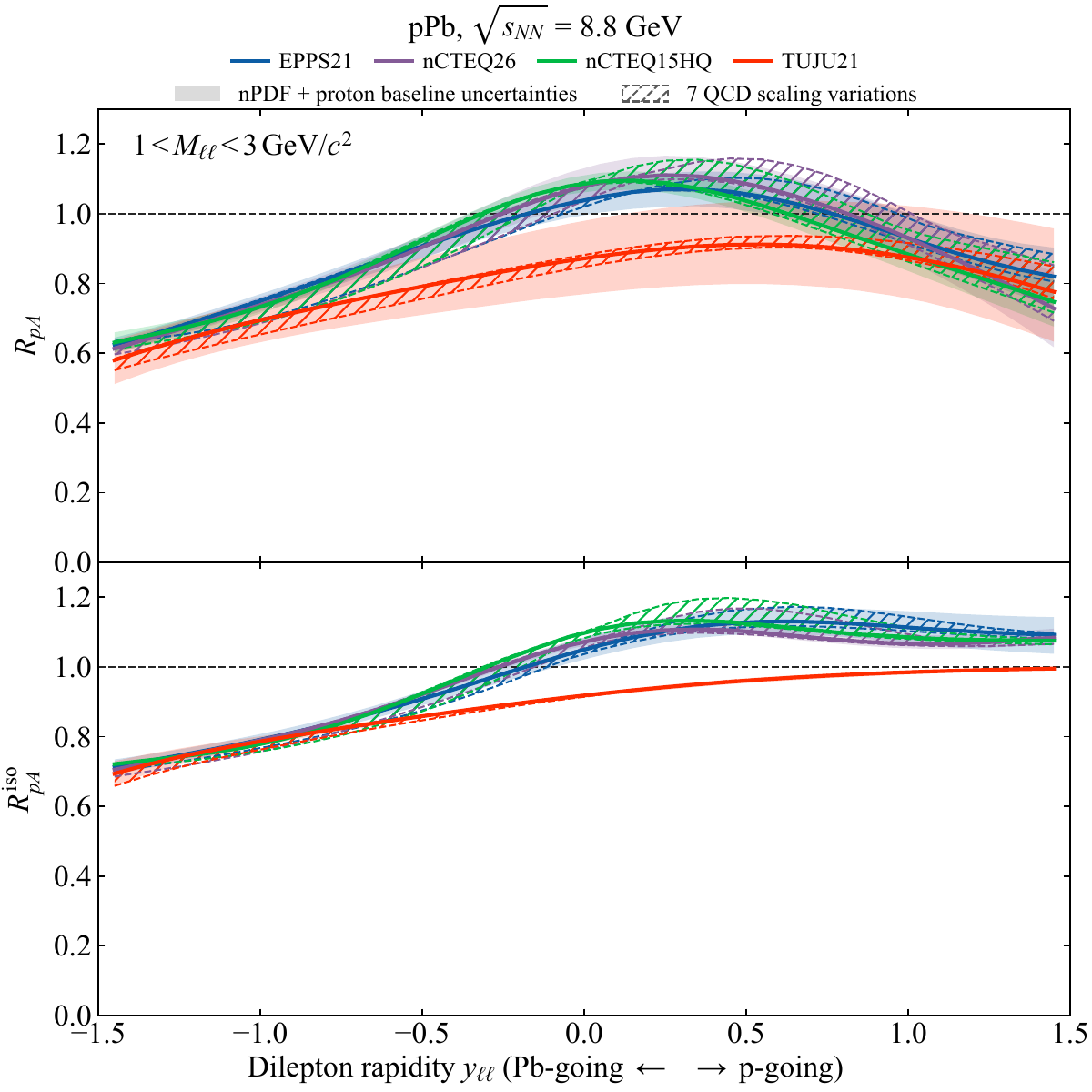}
    \caption{$R_{pPb}$ (top) and $R_{pPb}^{\rm iso}$ (bottom) as a function of dilepton rapidity $y_{\ell\ell}$ in center-of-mass frame in pPb collisions at $\sqrt{s_{\rm NN}}$ = 8.8 GeV.}
    \label{fig:RpPb-iso-SPS}
\end{figure}

Figure~\ref{fig:RpPb-iso-LHC} compares $R_{pPb}^{\rm iso}$ with the full $R_{pPb}$ calculated using different nPDF sets as a function of dilepton rapidity in pPb collisions at LHC energy. The corresponding pO comparison is shown in Fig.~\ref{fig:RpO-iso-LHC}, while the SPS energy pPb case is shown in Fig.~\ref{fig:RpPb-iso-SPS}.

At backward rapidity, $y_{\ell\ell}<0$, $R_{pPb}^{iso}$ falls below unity. The suppression increases with $M_{\ell\ell}$ and as $\sqrt{s_{NN}}$ decreases. In this backward region, Eq.~\eqref{eq:x12} gives $x_1 < x_2$: the proton is probed at small $x_1$, where its quark and antiquark densities are comparable, while the nucleus is probed at larger $x_2$, where the valence quark densities dominate, and $u(x_2)>d(x_2)$.
For example, at LHC energy, $M_{\ell\ell}=10$ GeV/$c^2$ and $y_{\ell\ell}=-4$ give $x_2\sim0.1$, while at SPS energy, $M_{\ell\ell}=1$ GeV/$c^2$ and $y_{\ell\ell}=-1$ give $x_2\sim0.31$. In this region, Fig.\ref{fig:free_proton_pdfs} clearly shows $u(x_2)>d(x_2)$. The process is then dominated by annihilation between a quark from the nucleus and an antiquark from the proton. Neglecting the light-quark sea asymmetry of the proton at small $x_1$, $\bar{u}(x_1)\simeq\bar{d}(x_1)$, Eq.~\eqref{eq:RpPb-iso} gives
\begin{equation}\label{eq:RpPb-iso-bkwd}
    R_{pPb}^{\rm iso} \simeq \frac{Z}{A} + \frac{A-Z}{A}\frac{4d(x_2)+u(x_2)}{4u(x_2)+d(x_2)}
\end{equation}
Since $u(x_2)>d(x_2)$, the last fraction is smaller than one, and $R_{\rm pPb}^{\rm iso}<1$. A similar backward-rapidity suppression appears for the isoscalar nucleus $^{16}\mathrm{O}$ (Fig.\ref{fig:RpO-iso-LHC}), because the reference is $pp$. Eskola et al.~\cite{Eskola:2000xv} found small isospin corrections for $pA$ ratios because their reference is proton-deuteron.

At forward rapidity, $y_{\ell\ell}>0$, one has $x_1 > x_2$. The proton is probed at larger $x_1$, while the nucleus is probed at smaller $x_{2}$. Thus, quark densities dominate in beam 1. Keeping only the $q(x_1)\bar q(x_2)$ terms gives
\begin{align}
\sigma_{pp}&\simeq\frac{4}{9}\,u(x_1)\bar u(x_2)+\frac{1}{9}\,d(x_1)\bar d(x_2)\\
\sigma_{pn}&\simeq\frac{4}{9}\,u(x_1)\bar d(x_2)+\frac{1}{9}\,d(x_1)\bar u(x_2)
\end{align}
and therefore
\begin{equation}\label{eq:pn-minus-pp-forward}
\sigma_{pn}-\sigma_{pp}\simeq\frac{1}{9}\Big[4u(x_1)-d(x_1)\Big]\Big[\bar d(x_2)-\bar u(x_2)\Big]
\end{equation}
For sufficiently large $x_1$, one has $u(x_1) > d(x_1)$. Thus, any flavor asymmetry of the light-quark sea of the nucleon will affect the sign of Eq.\ref{eq:pn-minus-pp-forward}. In particular, $\bar{d}(x_2) > \bar{u}(x_2)$ gives $\sigma_{pn} > \sigma_{pp}$, and hence $R_{pPb}^{iso}>1$. 

This explains why, at SPS energy, Fig.\ref{fig:RpPb-iso-SPS} shows an enhancement $R_{pPb}^{iso}>1$ at forward rapidity for EPPS21, nCTEQ26 and nCTEQ15HQ. For most PDF sets, light-quark sea asymmetry is concentrated in the range $x\sim0.01$-$0.3$. In the forward region at SPS energy, for $1<M_{\ell\ell}<3$ GeV/$c^2$ and $y_{\ell\ell}=1$, one has $x_1\sim0.3-0.9$ and $x_2\sim0.04-0.13$, which lies in this range. An enhancement of nuclear modification factor in pA collisions at SPS energies is therefore sensitive light-quark sea asymmetry of the nucleon, which was measured at SPS~\cite{NA51:1994xrz} and at Fermilab~\cite{NuSea:2001idv}, most recently by the SeaQuest collaboration~\cite{FNALE906:2022xdu}. TUJU21 is the only set that does not show this enhancement: its proton baseline has flavor-symmetric light sea, $\bar u=\bar d$ at all $x$.

At LHC energies, in contrast, Fig.\ref{fig:RpPb-iso-LHC} and \ref{fig:RpO-iso-LHC} show that the isospin effect is negligible, $R_{pPb}^{\rm iso}\sim1$. Indeed, in this region, $x_2$ is small: for exmaple $x_2\sim7\cdot10^{-5}-7\cdot10^{-4}$ for $1<M_{\ell\ell}<10$ GeV/$c^2$ and $y_{\ell\ell}=1$, so that $u(x_2)\sim d(x_2)$ and $\bar{u}(x_2)\sim \bar{d}(x_2)$, and $\sigma_{pn}\simeq\sigma_{pp}$. The suppression of $R_{pPb}$ obtained with the full nPDFs is therefore caused by CNM effects.

\begin{figure*}[htbp]
    \centering
    \includegraphics[scale=0.42]{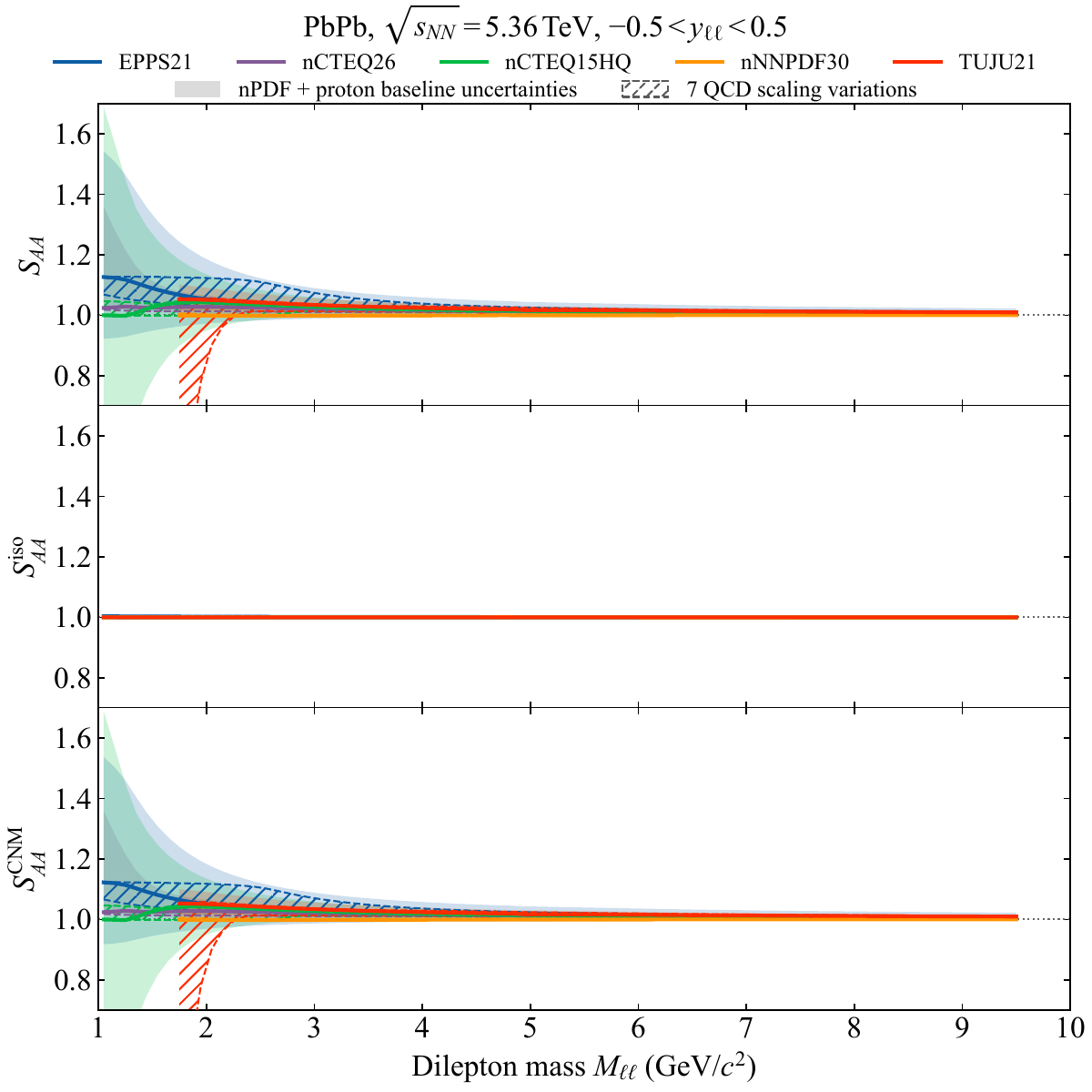}
    \includegraphics[scale=0.42]{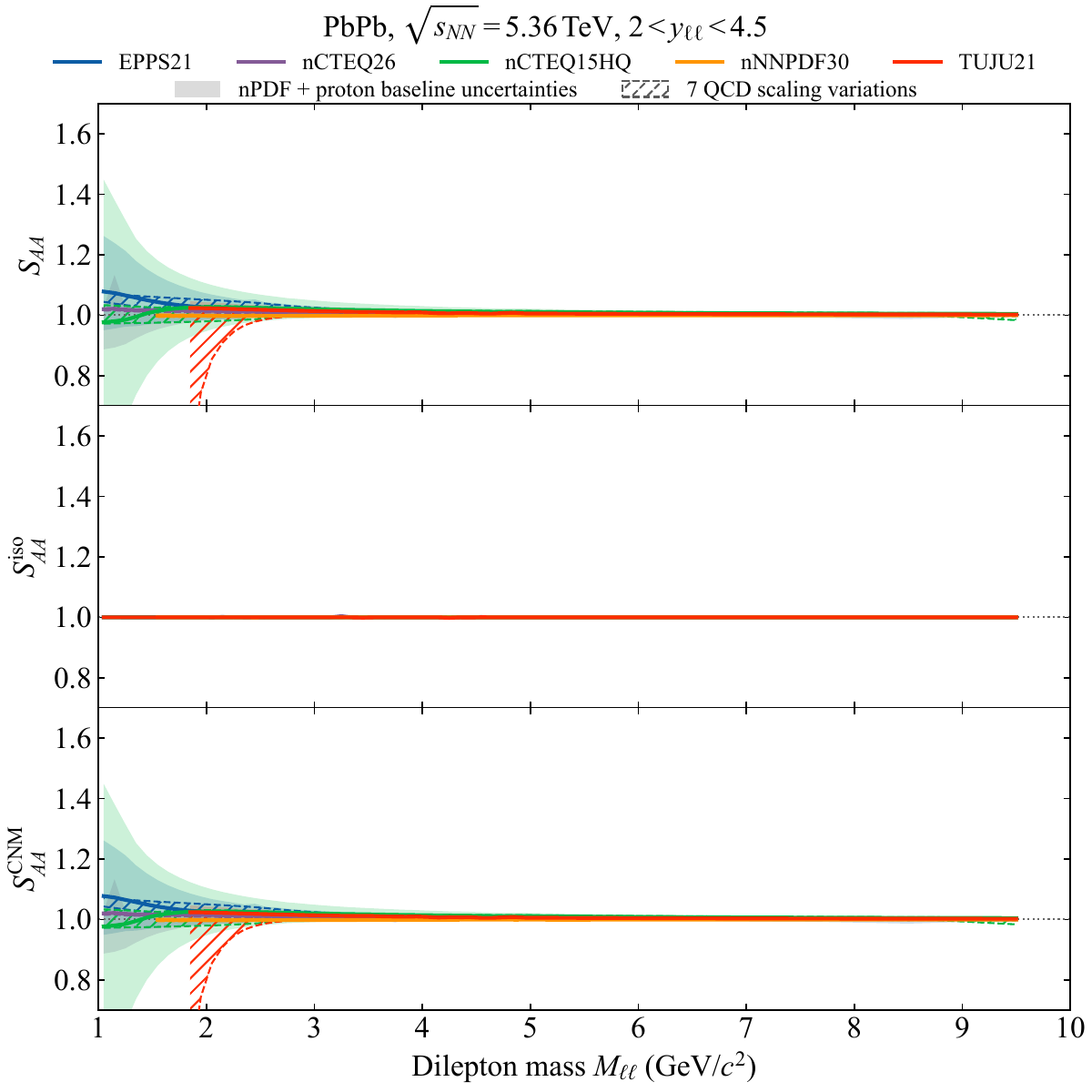}
    \caption{$S_{AA}$ as a function of dilepton mass in PbPb collisions at $\sqrt{s_{\rm NN}}$ = 5.36 TeV for $-0.5 < y_{\ell\ell} < 0.5$ (left) and $2.0 < y_{\ell\ell} < 4.5$ (right) with the same energy in pPb collisions. Bands show nPDF + proton baseline uncertainty and scaling variations at 68\% CL.}
    \label{fig:saa_PbPb_5360_same}
\end{figure*}

\begin{figure*}[htbp]
    \centering
    \includegraphics[scale=0.42]{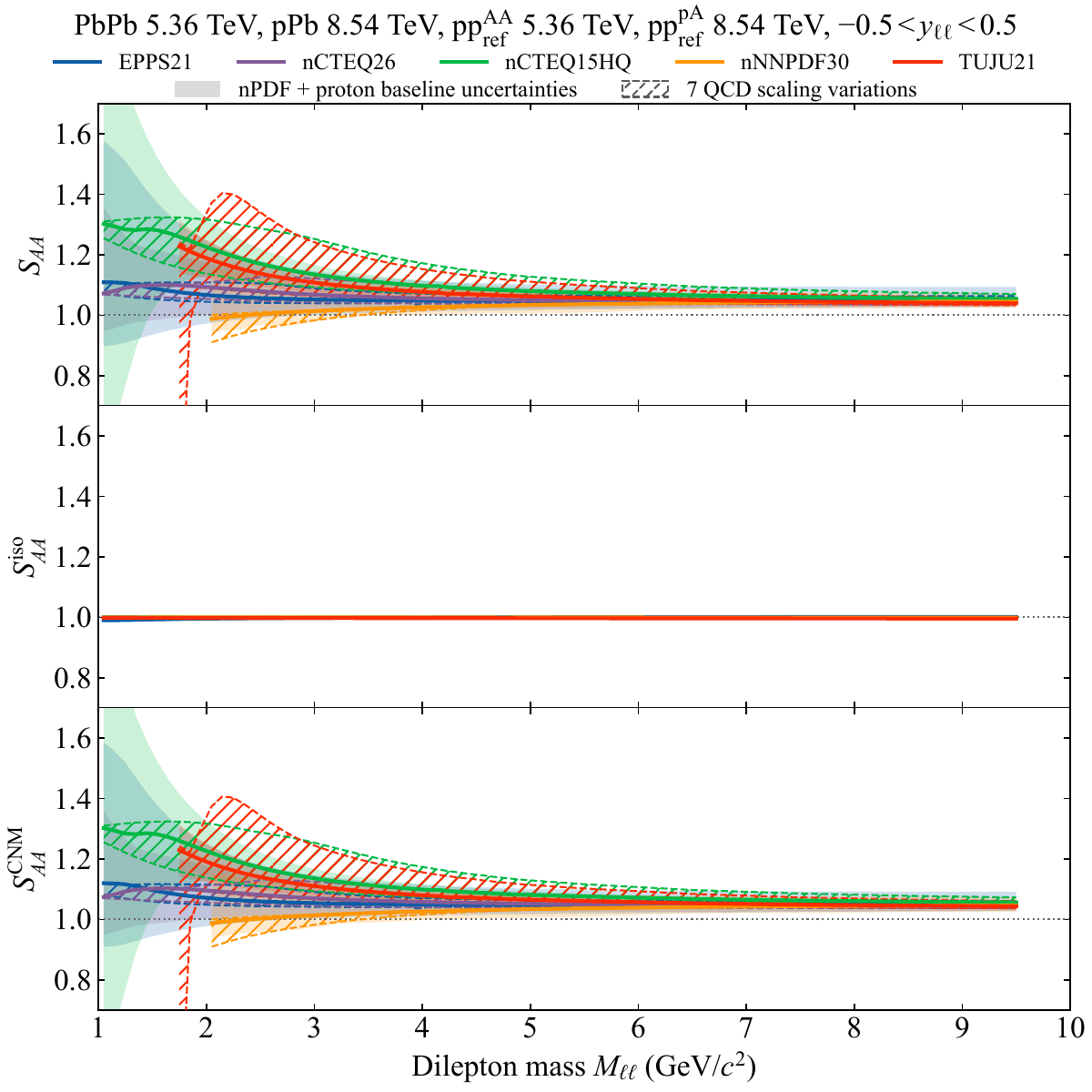}
    \includegraphics[scale=0.42]{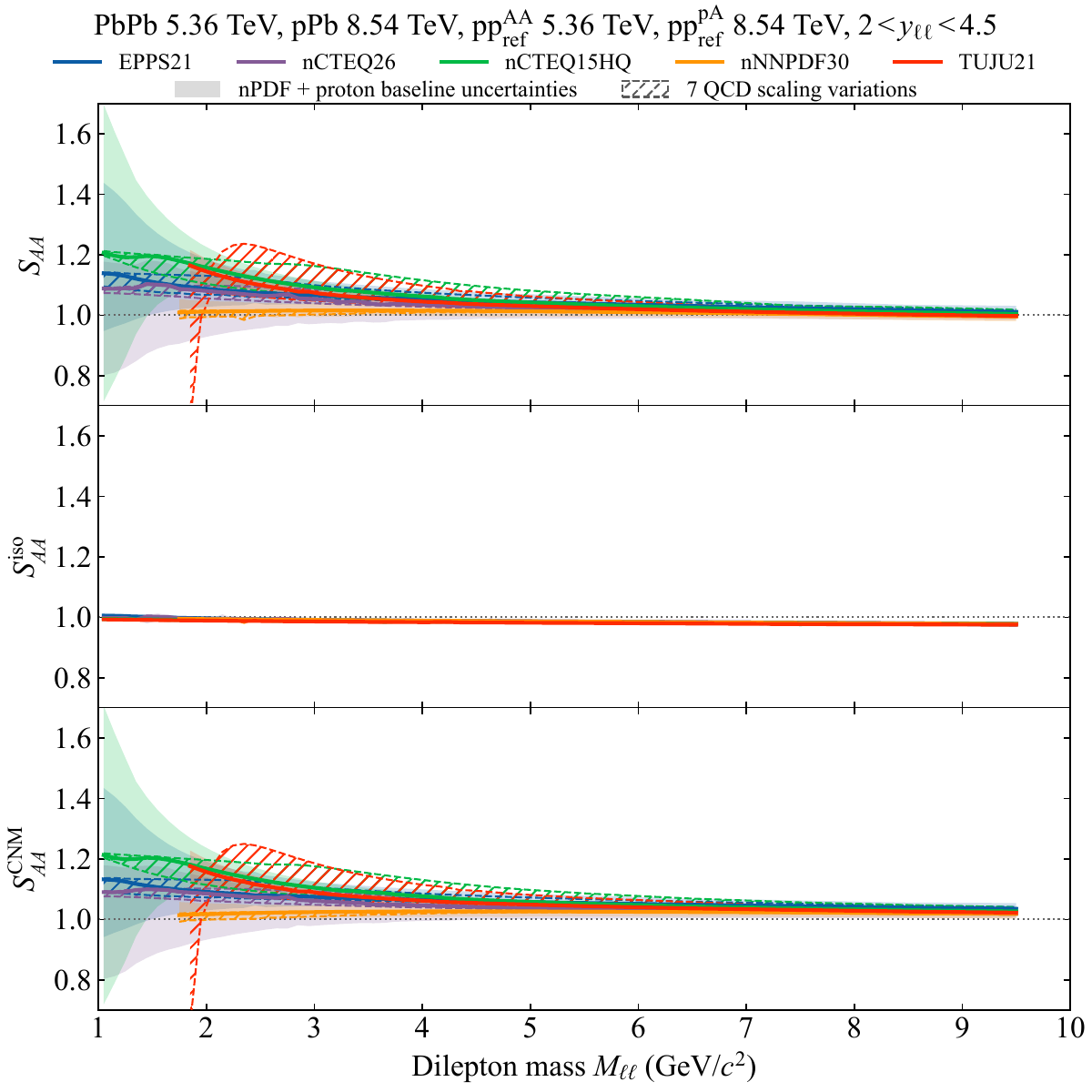}
    \caption{$S_{AA}$ as a function of dilepton mass in PbPb collisions at $\sqrt{s_{\rm NN}}$ = 5.36 TeV for $-0.5 < y_{\ell\ell} < 0.5$ (left) and $2.0 < y_{\ell\ell} < 4.5$ (right) with the mixed energy in pPb collisions. Bands show nPDF + proton baseline uncertainty and scaling variations at 68\% CL.}
    \label{fig:saa_PbPb_5360_mixed}
\end{figure*}

The isospin effect also contributes in $AA$ collisions. The ratio of the isospin effect on $AA$ collisions compared to the product of $pA$ and $Ap$ collisions is expressed as
\begin{equation}
\label{eq:double-iso}
S_{AA}^{\rm iso}=\frac{R_{\rm AA}^{\rm iso}}{R_{\rm pA}^{\rm iso}R_{\rm Ap}^{\rm iso}}
=1+\left(\frac{A-Z}{A}\right)^2
\frac{
\sigma_{nn}\sigma_{pp}-\sigma_{pn}\sigma_{np}
}{
\sigma_{pA}^{\rm iso}
\sigma_{Ap}^{\rm iso}
}
\end{equation}
The second term measures the non-factorization of the isospin effect. It vanishes when $u=d$ and $\bar{u}=\bar{d}$, in which case $\sigma_{nn}\sigma_{pp}=\sigma_{pn}\sigma_{np}$.

At forward rapidity, $x_1>x_2$, beam 1 is probed at large $x_1$, where the quark densities dominate, while beam 2 supplies the antiquark at smaller $x_2$. Keeping only the $q(x_1)\bar q(x_2)$ terms gives:
\begin{equation}\label{eq:double-iso-forward}
\sigma_{nn}\sigma_{pp}-\sigma_{pn}\sigma_{np}\simeq\frac{4}{81}
\Big[u(x_1)^{2}-d(x_1)^{2}\Big]\Big[\bar u(x_2)^{2}-\bar d(x_2)^{2}\Big]
\end{equation}
For sufficiently large $x_1$, $u(x_1) > d(x_1)$, so the first bracket is positive. Deviation of $S_{AA}^{\rm iso}$ from unity is then set by light-quark sea asymmetry at $x_2$. For $\bar d(x_2)>\bar u(x_2)$, one has $S_{AA}^{\rm iso}<1$.

At midrapidity, $x_1=x_2$, both orderings contribute equally, giving
\begin{equation}\label{eq:double-iso-central}
\begin{aligned}
\sigma_{nn}\sigma_{pp}-\sigma_{pn}\sigma_{np}
&\simeq\left(\frac{4}{9}\right)^2\Big(u(x_1)\bar{u}(x_1)-d(x_1)\bar{d}(x_1)\Big)^2\\
&-\left(\frac{5}{9}\right)^2\Big(u(x_1)\bar{d}(x_1)-d(x_1)\bar{u}(x_1)\Big)^2
\end{aligned}
\end{equation}
At small $x$, where $u\simeq d$ and $\bar u\simeq\bar d$, both brackets vanish and $S_{AA}^{\rm iso}\rightarrow1$. At larger $x$, the impact of isospin on $S_{AA}^{\rm iso}$ depends on the precise $\bar d/\bar u$ and $u/d$ contents of the baseline proton PDF in the $x$ range probed by the given energy and dilepton mass.

In the following results, we use the free-nucleus PDFs of Eq.~\eqref{eq:free-pdf} to isolate the isospin contribution through $S_{AA}^{\rm iso}$ using the proton baselines of EPPS21, nCTEQ15HQ, nCTEQ26, nNNPDF3.0 and TUJU21, indicated in Tab.\ref{tab:npdfs}. PDF uncertainties are propagated by evaluating the double ratio for each member, using the corresponding proton and isospin-only PDFs consistently within each member.

\begin{figure*}[htbp]
    \centering
    \includegraphics[scale=0.42]{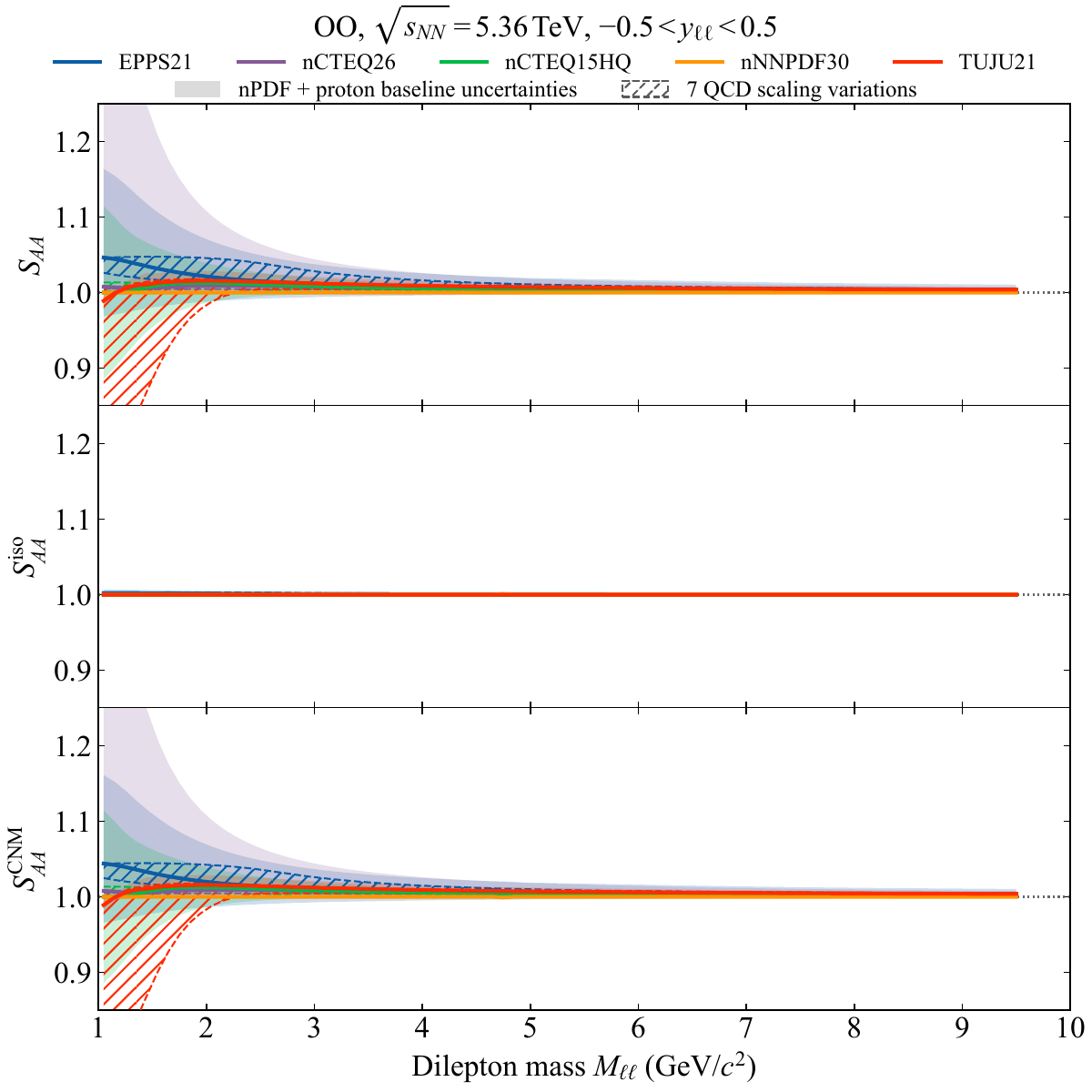}
    \includegraphics[scale=0.42]{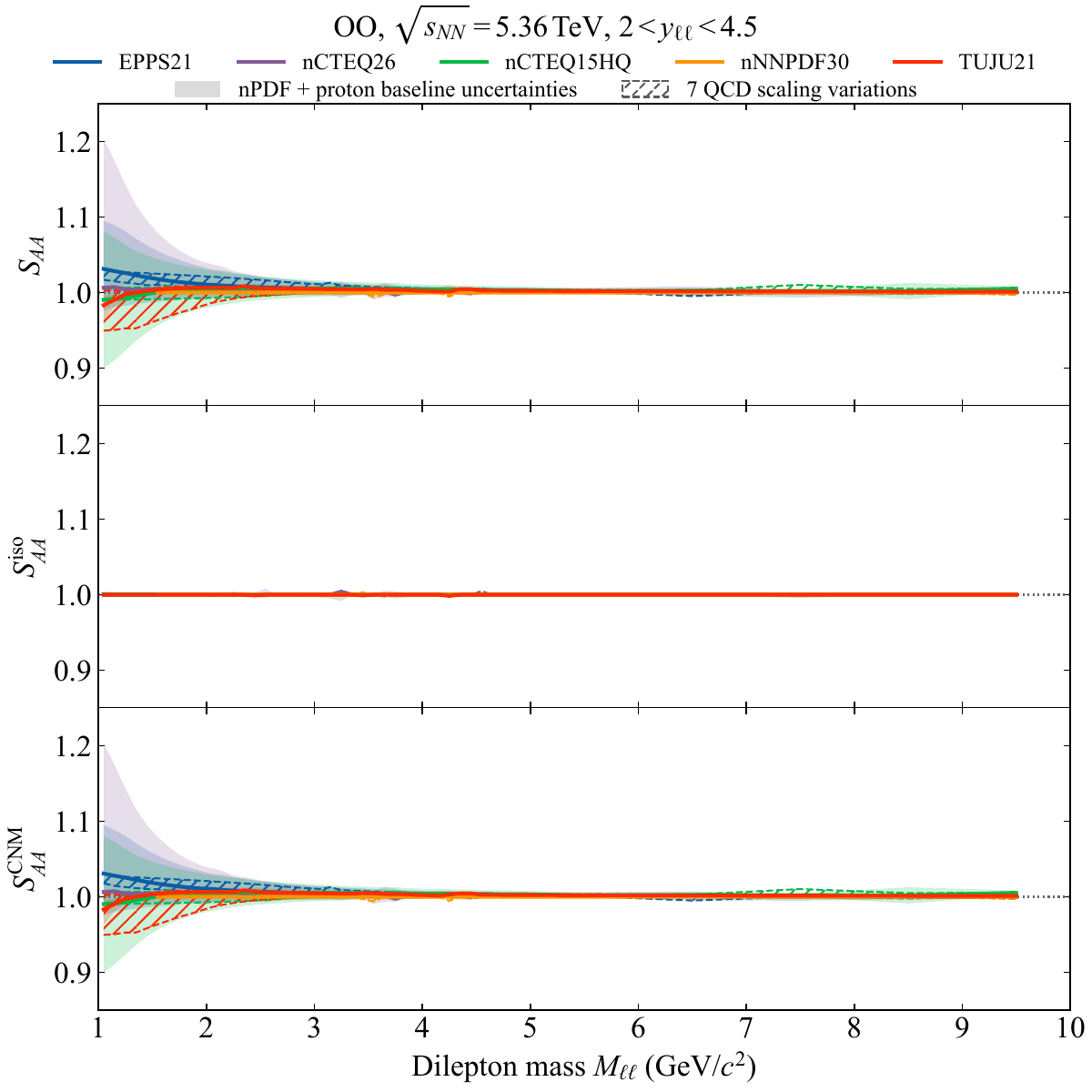}
    \caption{$S_{AA}$ as a function of dilepton mass in OO collisions at $\sqrt{s_{\rm NN}}$ = 5.36 TeV for $-0.5 < y_{\ell\ell} < 0.5$ (left) and $2.0 < y_{\ell\ell} < 4.5$ (right) with the same energy in pO collisions. Bands show nPDF + proton baseline uncertainty and scaling variations at 68\% CL.}
    \label{fig:saa_OO_5360_same}
\end{figure*}
\begin{figure*}[htbp]
    \centering
    \includegraphics[scale=0.42]{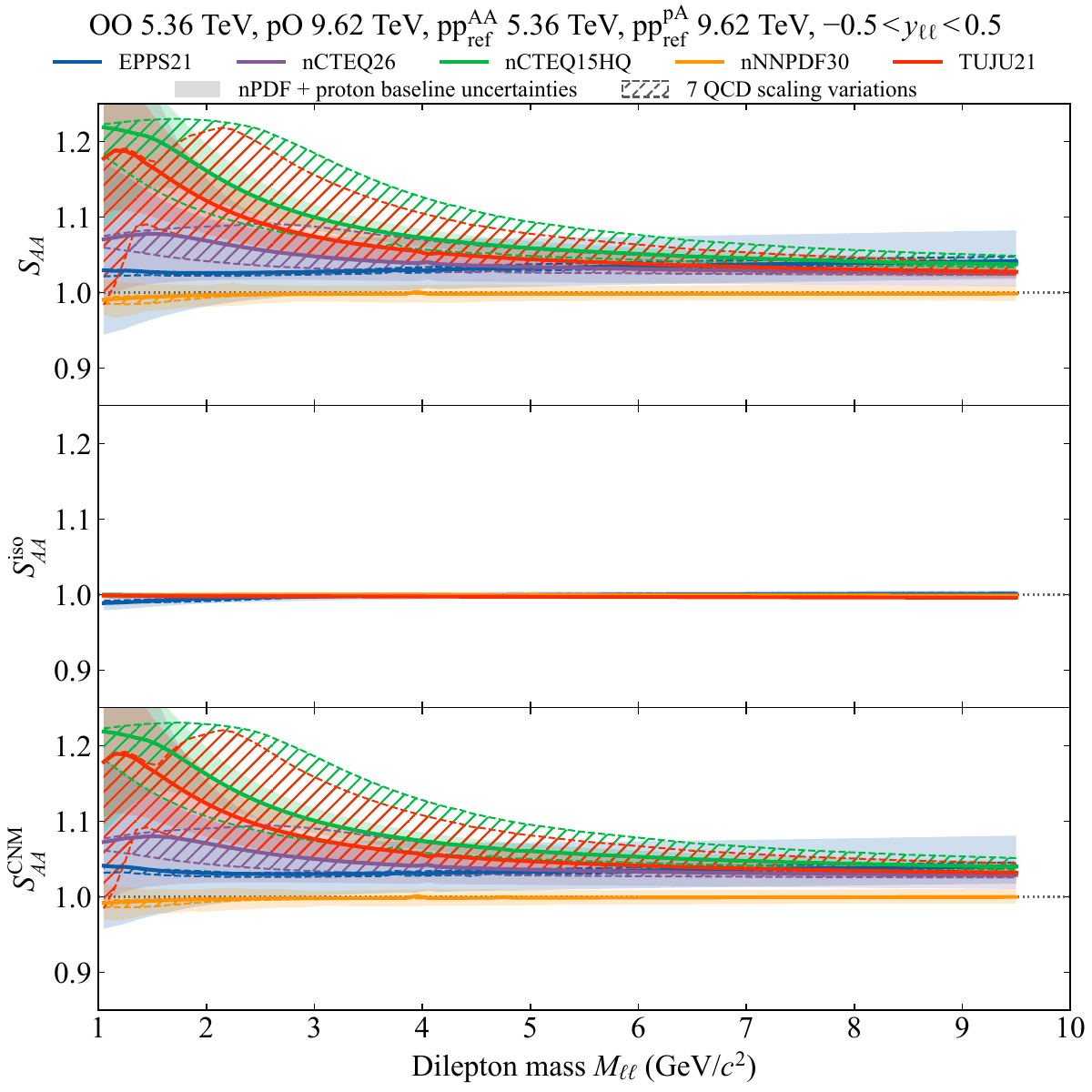}
    \includegraphics[scale=0.42]{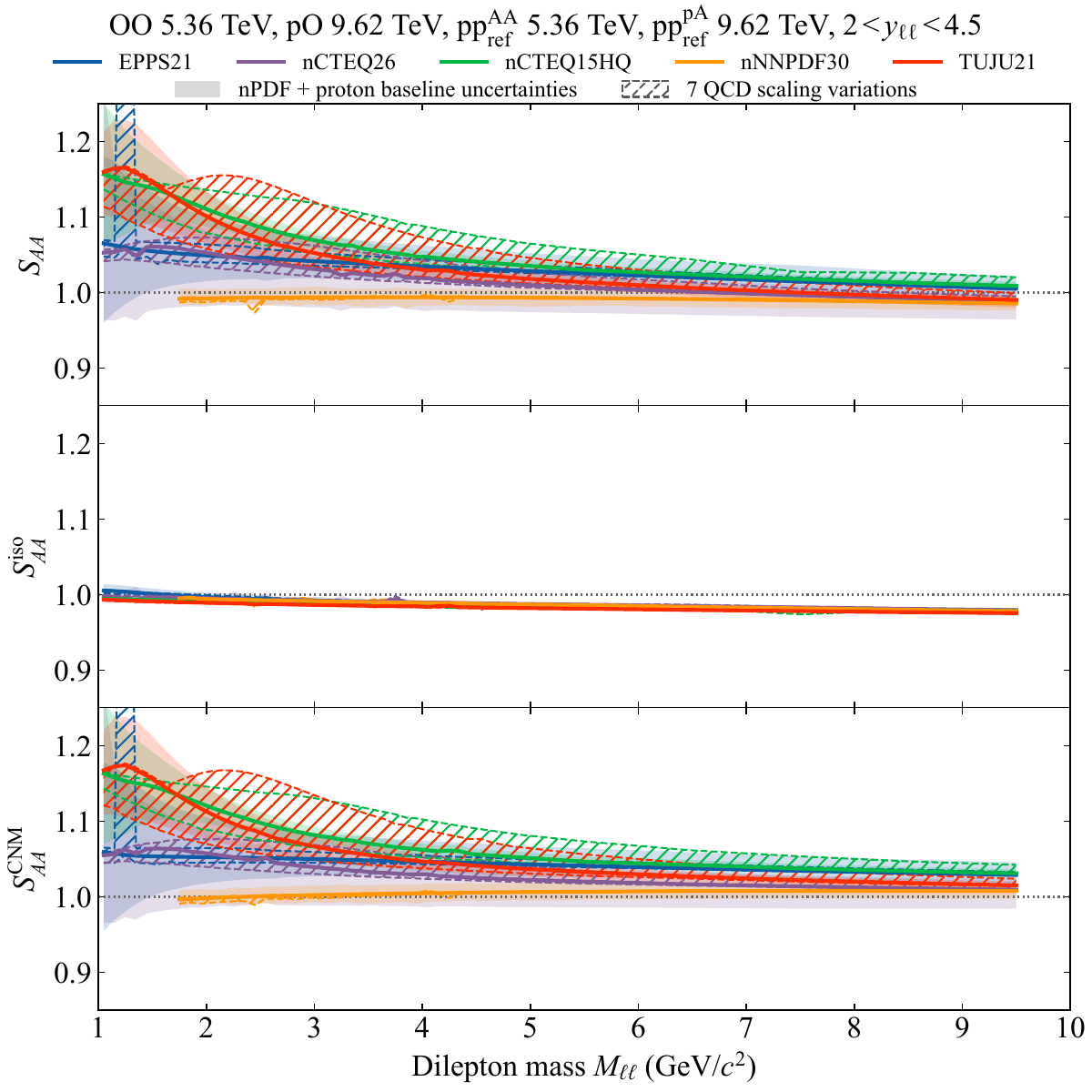}
    \caption{$S_{AA}$ as a function of dilepton mass in OO collisions at $\sqrt{s_{\rm NN}}$ = 5.36 TeV for $-0.5 < y_{\ell\ell} < 0.5$ (left) and $2.0 < y_{\ell\ell} < 4.5$ (right) with the mixed energy in pO collisions. Bands show nPDF + proton baseline uncertainty and scaling variations at 68\% CL.}
    \label{fig:saa_OO_5360_mixed}
\end{figure*}

\section{Results}\label{sec:results}

During Run 3 (2022-2025), the LHC delivered PbPb, OO, pp collisions at $\sqrt{s_{NN}}$ = 5.36 TeV, and pO collisions at $\sqrt{s_{NN}}$ = 9.62 TeV. In addition, pPb collisions are planned for Run 4 of the LHC, although their collision energy has not been decided yet as of today. In this section, we present DYTurbo calculations for $S_{AA}$ of Drell-Yan in these systems, as a function of dilepton mass. For $S_{PbPb}$, we consider two scenarios for the future pPb reference energy : $\sqrt{s_{NN}}$ = 5.36 TeV and 8.54 TeV. Similarly, for $S_{OO}$, we compare a pO reference at Run 3 energy, $\sqrt{s_{NN}}$ = 9.62 TeV, with one at $\sqrt{s_{NN}}$ = 5.36 TeV. This comparison allows to highlight the effect of a mismatch between $AA$ and $pA$ collision energies on $S_{AA}$.

Furthermore, the SMOG2 apparatus~\cite{CERN-LHCC-2019-005} in the LHCb experiment also allows studies in fixed-target collisions by injecting gas in a storage cell near the interaction point of LHCb. During Run 2 and 3, several gases were injected, including hydrogen $^1\mathrm{H}$ and argon $^{40}\mathrm{Ar}$, yielding large pAr data samples~\cite{BoenteGarcia:2024kba, LHCb:2026taw}. To illustrate the potential of SMOG2 for Drell-Yan studies in $AA$ collisions, we consider a hypothetical Run 4 scenario in which argon ions are injected into the LHC beams. In this scenario, LHCb would be able to measure ArAr and Arp in fixed-target mode, giving access to $S_{AA}$ in ArAr collisions at $\sqrt{s_{\rm NN}}$ = 70.9 GeV. This scenario is meant only as an illustration of the physics potential of SMOG2, rather than a recommendation of a specific run plan.

Finally, we present fixed-target calculations of $S_{AA}$ at SPS energy. Indeed, SPS will provide proton and Pb-ion beams for future fixed-target experiments, enabling dilepton studies at lower $\sqrt{s_{NN}}$. In particular, the objective of the future NA60+/DiCE experiment planned for 2031, is to perform precise measurement of thermal dimuons in $AA$ collisions, at three collision energies, $\sqrt{s_{\rm NN}}$ = 6.3, 8.8, and 16.8 GeV. Such measurement will require a precise control over the Drell-Yan baseline and therefore motivates a quantitative study of isospin and CNM effects on Drell-Yan. The size of these corrections in PbPb collisions at $\sqrt{s_{NN}}=17.2$ GeV was estimated at LO with the EKS98 nuclear PDFs~\cite{Eskola:2000xv}. Our calculations revisit this approach at NLO at $\sqrt{s_{\rm NN}}$=8.8 GeV using modern nPDF sets, while explicitly separating isospin and CNM contributions.

\subsection{Collider mode}
Figure~\ref{fig:saa_PbPb_5360_same} shows $S_{AA}$, $S_{AA}^{\rm iso}$ and $S_{AA}^{\rm CNM}$ as a functions of dilepton mass in PbPb collisions at $\sqrt{s_{\rm NN}}$ = 5.36 TeV for midrapidity (left) and forward rapidity (right), using the same collision energy for the pPb reference. The isospin-only ratio $S_{AA}^{\rm iso}$ is flat at unity, indicating that isospin corrections to $S_{AA}$ are negligible at LHC energy when the AA and pA collision energies are matched. Indeed, at mid-rapidity, $x\sim 10^{-4} - 10^{-3}$ for $1 < M < 10$ GeV/$c^2$, while at forward rapidity $x_1\sim4\cdot10^{-3}-4\cdot10^{-2}$ and $x_2\sim10^{-5}-10^{-4}$. Deviations of $S_{AA}$ from unity are therefore dominated by CNM effects, which become apparent for $M_{\ell\ell} \lesssim 3$ GeV/$c^2$. Results for nNNPDF3.0 and TUJU21 are shown only for $M_{\ell\ell}>1.8$ GeV/$c^2$, below which the calculated cross sections become negative. At low mass, the uncertainties are mostly dominated by nPDF uncertainties, except for TUJU21 for which scale uncertainties dominate for $M\lesssim2.5$ GeV/$c^2$. For the nNNPDF3.0 set, both nPDF and scale uncertainties largely cancel in double ratio.

Figure~\ref{fig:saa_PbPb_5360_mixed} displays similar results, when the pPb reference is evaluated at $\sqrt{s_{\rm NN}}$ = 8.54 TeV instead of 5.36 TeV. At midrapidity, in the high mass region, $S_{AA}$ is systematically above unity, by $\sim$ 5\%. At $M_{\ell\ell}$ = 1 GeV/$c^{2}$, it reaches 1.1 for EPPS21 and nCTEQ26, and about 1.3 for nCTEQ15HQ. At forward rapidity and for the same dilepton mass, the different predictions range between 1.1 and 1.2. In this mixed-energy configuration, scale uncertainties cancel less effectively and dominate for $M_{\ell\ell}\gtrsim 2$ GeV/$c^2$, with the exception of EPPS21. At lower masses, nPDF uncertainties remain dominant. A slight decrease of $S_{AA}^{\rm iso}$ at large mass is also visible at forward rapidity, down to about 0.99 at large mass. 

Figures~\ref{fig:saa_OO_5360_same} and~\ref{fig:saa_OO_5360_mixed} show the corresponding results for OO collisions at $\sqrt{s_{\rm NN}}$ = 5.36. In the mixed-energy configuration shown in Fig.~\ref{fig:saa_OO_5360_mixed}, deviations of $S_{AA}$ reach about 1.2 at $M_{\ell\ell}$ = 1 GeV/$c^{2}$ for nCTEQ15HQ and TUJU21. At large mass,  EPPS21, nCTEQ26, TUJU21 and nCTEQ15HQ reach about 1.03, while the
nNNPDF3.0 predictions remain close to unity. At forward rapidity, $S_{AA}^{\rm iso}$ decreases to about 0.98.

Overall, see that in collider mode, when the $AA$ and $pA$ energies are matched, $S_{AA}$ is within few percents of unity for $M_{\ell\ell} \gtrsim 3$ GeV/$c^2$. At lower mass, deviations of about 13\% are observed for EPPS21 in PbPb at midrapidity. Larger deviations occur when the AA and pA reference energies differ, especially at low mass. Isospin corrections are negligible for the same-energy configuration, but reach few percents at high mass and forward rapidity in the mixed-energy configuration.

\begin{figure}[htbp]
    \centering
    \includegraphics[scale=0.42]{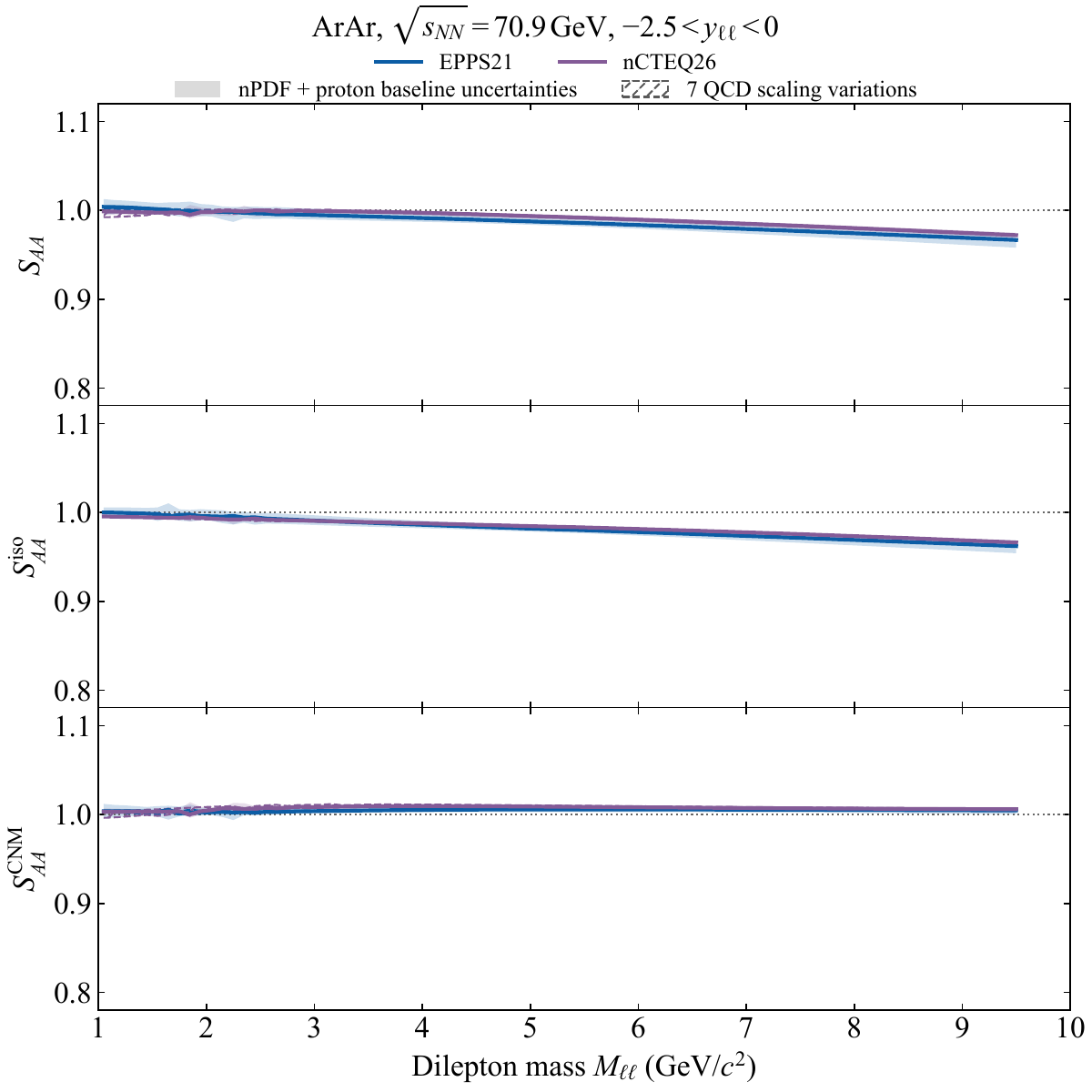}
    \caption{$S_{AA}$ as a function of dilepton mass in ArAr collisions at $\sqrt{s_{\rm NN}}$ = 70.9 GeV for $-2.5 < y_{\ell\ell} < 0.0$ with the same energy in pAr collisions. Bands show nPDF + proton baseline uncertainty and scaling variations at 68\% CL.}
    \label{fig:saa_ArAr_70.9_same_fwd}       
\end{figure}

\subsection{Fixed-target mode}

We now turn to fixed-target configurations. $S_{AA}$ for ArAr collisions at $\sqrt{s_{\rm NN}}$ = 70.9 GeV, in the SMOG2 scenario, is shown in Fig.~\ref{fig:saa_ArAr_70.9_same_fwd}. The nPDFs for $^{40}$Ar are currently available only from EPPS21 and nCTEQ26 collaborations. In this configuration, deviations of $S_{AA}$ from unity are dominated by isospin effects, which are most visible at large mass, as the probed $x$ increases, reaching $S_{AA}^{\rm iso}\sim0.97$. Indeed, for $y_{\ell\ell}=-1.5$, $x_2\sim6\cdot10^{-2}-0.6$, while $x_1$ remains below about $0.03$. $S_{AA}^{\rm CNM}$ remain flat at unity, indicating that CNM effects factorize effectively between $AA$ and $pA$/$Ap$. For isospin effects, $u$ and $d$ (anti)quark asymmetries at large mass break factorization. In this $x$ range, the nPDFs considered here are also better constrained than at very small or very large $x$, and the uncertainties cancel more effectively in $S_{AA}$ than for the other collision energies considered.

\begin{figure}[htbp]
    \centering
    \includegraphics[scale=0.42]{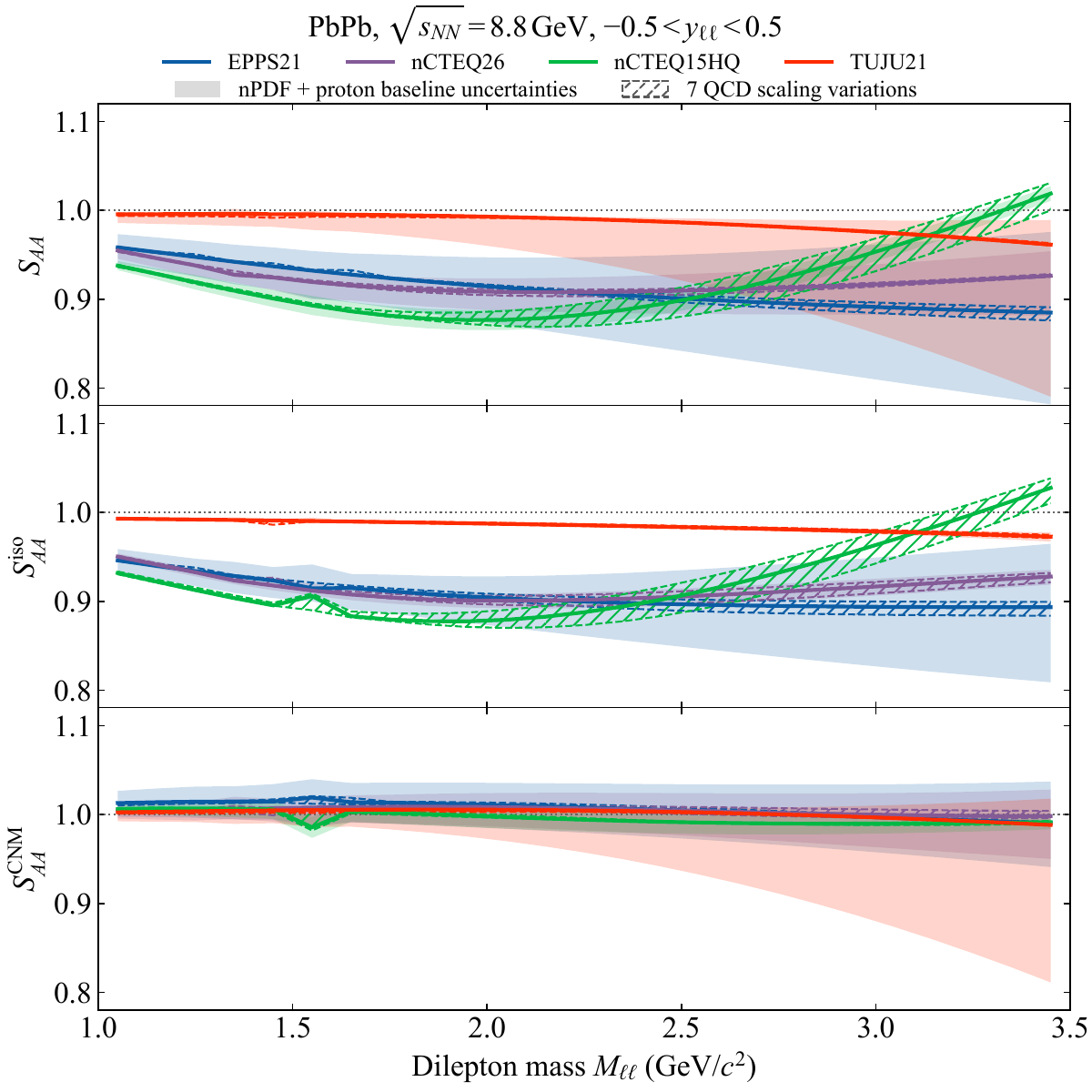}
    \caption{$S_{AA}$ as a function of dilepton mass in PbPb collisions at $\sqrt{s_{\rm NN}}$ = 8.8 GeV for $-0.5 < y_{\ell\ell} < 0.5$ with the same energy in pPb collisions. Bands show nPDF + proton baseline uncertainty and scaling variations at 68\% CL.}
    \label{fig:saa_PbPb_8.8_same_mid}       
\end{figure}

Figure~\ref{fig:saa_PbPb_8.8_same_mid} shows $S_{AA}$ in PbPb collisions at $\sqrt{s_{NN}}=8.8$~GeV. In this configuraiton, $S_{AA}^{\rm iso}$ deviates substantially from unity, to a greeater extent than in the SMOG2 case, because of large $u$/$d$ and $\bar{d}$/$\bar{u}$ asymmetries. At this energy, $x\sim0.11$-$0.40$ for $y_{\ell\ell}=0$. Results for nNNPDF3.0 are not shown as the cross sections become negative at large $x$. TUJU21 behaves differently than other nPDFs, because its proton baseline imposes $\bar{u} = \bar{d} = s = \bar{s}$ in its global fitting. Thus, deviations from unity of $S_{AA}^{\rm iso}$ for TUJU21 are mostly driven by $u$/$d$ asymmetry.  The rise of $S_{AA}^{\rm iso}$ at large mass for nCTEQ15HQ corresponds to an opposite sea asymmetry, $\bar{u}>\bar{d}$, which is a feature of that set for $x\gtrsim0.3$. 

Reference~\cite{Eskola:2000xv} showed that DY production in PbPb collisions at $\sqrt{s_{\rm NN}}=17.2$~GeV is sensitive to nuclear modifications of sea quarks in the EMC region. That study separated isospin corrections from genuine CNM effects. Our double ratio makes the same separation explicit through $S_{AA}=S_{AA}^{\rm CNM}\times S_{AA}^{\rm iso}$. In the antishadowing-EMC kinematics relevant at $\sqrt{s_{\rm NN}}=8.8$~GeV, we find $S_{AA}^{\rm CNM}\simeq1$. Thus, CNM modifications factorize between $AA$ and $pA$ systems, even though CNM effects themselves can be large, while the large departure of $S_{AA}$ from unity is driven by isospin effects.


Overall, in fixed-target configuration, the lower collision energies lead to larger deviations of $S_{AA}$ from unity than those found in collider mode. These deviations are mostly driven by isospin effects, reflecting the important role of valence-quark and light-quark sea flavor asymmetries at the larger probed $x$ values.
\section{Summary} \label{sec:summary}
A hybrid approach is proposed to reduce experimental and theoretical uncertainties on nuclear effects in low-mass Drell-Yan dilepton production. The double ratio $S_{AA}= R_{AA}/(R_{pA}R_{Ap})$ is constructed so that once nuclear modification factors for $pA$ and $Ap$ are measured, the remaining model dependence uncertainty in the extraction of the CNM contribution to $S_{AA}$ is driven by isospin corrections, which are caused by differences between the $u$ and  $u$ quark and antiquark distributions in the proton. This approach is relevant for ALICE, ALICE 3, LHCb Upgrade I and II at the LHC, and NA60+/DiCE at the SPS, where studies of thermal and pre-equilibrium dilepton emission require a precise determination of the Drell-Yan baseline.

Using NLO calculations with several modern nPDF sets, we find that isospin corrections to $S_{AA}$ of low-mass Drell-Yan dilepton are mostly important at low collision energies, where large $x$ values are probed, and the $u$-$d$ and $\bar{d}$-$\bar{u}$ asymmetries affect Drell-Yan production. At LHC energies, the relevant $x$ values are much smaller, so that such effects are negligible. There, deviations of $S_{AA}$ from unity are dominated by CNM effects. At fixed-target energies, in contrast, the departure of $S_{AA}$ from unity is driven by isospin. Although CNM effects can be substantial in the nuclear modification factors $R_{AA}$, they largely cancel between the $AA$ and $pA\times Ap$ systems in the double ratio.

\begin{acknowledgements}
DS thanks Enrico Scomparin for interesting discussions at SPS energies.
MC thanks Michael Winn for interesting discussions.
\end{acknowledgements}

\bibliographystyle{utphys}
\bibliography{ref}

\end{document}